\documentclass[aps, prb, twocolumn,amsmath,amssymb,floatfix,reprint,longbibliography, nofootinbib]{revtex4-2}
\usepackage{graphicx}
\usepackage{physics}
\usepackage{times}
\usepackage{dcolumn}
\usepackage{hyperref} 
\hypersetup{colorlinks, allcolors=blue}
\allowdisplaybreaks
\begin{document}

\title{Enhancement of magnon-mediated nodal topological superconductivity in antialtermagnets}

\author{Kristian M{\ae}land}
\email[Contact author: ]{kristian.maeland@uni-wuerzburg.de}
\author{Bj{\"o}rn Trauzettel}
\affiliation{Institute for Theoretical Physics and Astrophysics, University of W{\"u}rzburg, D-97074 W{\"u}rzburg, Germany}
\affiliation{Würzburg-Dresden Cluster of Excellence ctd.qmat, D-97074 W{\"u}rzburg, Germany}

\begin{abstract}
Odd-parity-wave magnets have nondegenerate spin-split electron bands making them good candidates for unconventional superconductivity. The large nonrelativistic spin splitting indicates a strong electron-magnon coupling. Therefore, we explore intrinsic magnon-mediated superconductivity in these magnets. Spin is not a good quantum number due to the noncolinear magnetic ground state, so we obtain singlet-triplet mixing with all triplets. We find that the critical temperature can be significant, with an enhancement due to spinless fermions realized when the Fermi surface crosses the boundary of the first Brillouin zone. The magnon-mediated electron-electron interaction is repulsive at small momentum transfers leading to nodal time-reversal symmetric pairing of $d$-wave type. We consider a coplanar magnetic ground state on a 2D square lattice realizing an antialtermagnet. We keep the sublattice degree of freedom in the model, and find an antiperiodic superconducting gap function due to intersublattice pairing. The nodes in the gap function are topologically nontrivial, and we demonstrate Majorana flat bands at the edges. 
\end{abstract}

\maketitle

\section{Introduction}

Unconventional superconductors display additional properties beyond zero electrical resistance that are attractive for applications \cite{Sigrist}. Examples include $d$-wave superconductors with high critical temperature \cite{Lee2006highTc} and topological superconductors with Majorana edge states \cite{TopoSCrevSato, TopoQuantumCompRevModPhys}. Recently, altermagnets (AMs) and antialtermagnets (AAMs) have emerged as good candidates for intrinsic unconventional superconductivity, owing to their spin-split electron band structures \cite{Brekke2023Aug, Maeland2024Feb, LeraandMaeland2025Feb, mazin2022notes, ZhuPRB2023, Bose2024Nov, Chakraborty2024FFLOAM, Hong2025, Sun2026amSCexp, Franz2026amSC, Sukhachov2025pwaveSC, Khodas2026pMSC, Kim2026pMSC, Carmelo2026pMSC, Oh2026pMSCrepulsive}. AMs have colinear magnetic ground states (GSs) and even-parity spin splitting of electron and magnon bands \cite{Smejkal2022Feb, Smejkal2022Sep, Smejkal2022Dec, Roig2024MinimalModel, Leraand2026Mar, Petermann2025Dec, Petermann2026Sep, Ursin2026am}. 
Odd-parity-wave magnets have noncolinear ground states and odd-parity spin splitting of electron and magnon bands \cite{Hellenes2023pwave, Brekke2024pwave, Yu2025pMmodel, Mitscherling2026Mar, Eikeland2026Jun, Sim2026Jul, Neumann2026pMmagnon, Kravchuk2026magmoment, Maeland2026Sep}. AAMs are the subset of odd-parity-wave magnets \cite{Luo2025sym, Hayami2020fwave} with colinear spin expectation value for the bands \cite{Jungwirth2024LiebRev, Lange2026aam}.
Many candidate materials exist for AMs and AAMs \cite{Smejkal2022Dec, Hellenes2023pwave, Lange2026surfaceAM, Chang2025Lieb}, with ample experimental evidence \cite{osumi2023MnTe, LeePRL2024MnTe, krempasky2024MnTe, reimers2023CrSb, Ding2024CrSb, Zhang2025LiebExp, Jiang2024AMLiebExp, Wei2024AMLiebExp, Regmi2025CoNb4Se8, Dale2024CoNb4Se8ARPES, Wu2019CNAOexp, Gabler2008Ce3InN, Shi2016Mn3GaN, Zhou2025CeNiAsO, ZhangShen2026JunCNAO, ZhangZhou2026JunCNAO, ZhangChen2026MayCNAO, Song2025CominPwaveExp, Yamada2025pMexp}.

Viewed in the band basis, the nondegenerate Fermi surfaces (FSs) in both AMs and AAMs lead to odd-parity superconducting gap functions. Still, their properties are distinct.
In altermagnets, spin-polarized spin-triplet Cooper pairs dominate \cite{Brekke2023Aug, Maeland2024Feb, LeraandMaeland2025Feb, Sun2026amSCexp, Franz2026amSC}. For instance by applying magnetic fields, one can then generate spin-polarized supercurrents, which can be applied in superconducting spintronics \cite{Linder2015Scspintronics}. Meanwhile, in AAMs, singlet-triplet mixing of the unpolarized Cooper pairs mimicking Ising superconductivity has been predicted \cite{Khodas2026pMSC}. Since spin is not a good quantum number due to the noncolinear magnetic GS, we show in this paper that rather a full mixing of singlet and all three triplets should be expected. 

With their large exchange-driven nonrelativistic spin splitting, AMs and AAMs likely host a strong electron-magnon coupling. Thus, they appear to be good candidates for magnon-mediated superconductivity, which otherwise has mostly been explored at interfaces between magnetic insulators and various nonmagnetic conductors \cite{KargarianFMTI, Erlandsen2020TIAFM, Hugdal2020FMTI, Mizuno2025magnonSC, EirikAFMNM, ThingstadEliashberg, SunMaeland2023Aug, SunMaeland2024Mar, Maeland2023AprPRL, Maeland2023DecTSC, VinasBostrom2024May, Bostrom2025Jul, Thingstad2025TMD, Sharma2026magnonSC, Gong2017BiNi, Vaughan2020BiNi, Nanda2026BiNi}. Metallic magnets allow the coupling between itinerant electrons and localized spins to occur onsite rather than across an interface, giving a much stronger effect \cite{Brekke2023Aug, Maeland2024Feb, Calvera2026mgSC}. Still, magnon-mediated superconductivity in AMs proves challenging, as the magnons have a well-defined spin and single-magnon processes cannot generate spin-polarized Cooper pairs. Even so, double-magnon-mediated superconductivity can generate spin-polarized Cooper pairs with nearly degenerate $p_x$- and $p_y$-wave gaps found from linearized gap equations \cite{Maeland2024Feb}. 

Recently, superconductivity with critical temperature $T_c \approx 16.3$~K was observed in a surface AM \cite{Hu2026surfaceAM, Lange2026surfaceAM, Jaeschke-Ubiergo2026surfaceAM} with Lieb lattice layers \cite{Sun2026amSCexp}. A subsequent theory study interprets this as spin-polarized Cooper pairing with $p_x+ip_y$-wave gaps \cite{Franz2026amSC} based on a phenomenological local and nearest neighbor attraction. Double-magnon processes is a likely candidate mechanism \cite{Maeland2024Feb}. When $p_x$ and $p_y$-wave solutions are nearly degenerate in the linearized gap equation, the complex chiral $p$-wave linear combinations typically minimize the free energy at lower temperatures \cite{SunMaeland2023Aug, SunMaeland2024Mar}.

Along with the experimental discovery of superconductivity in AMs, it has been realized that iron-based superconductors contain ordered magnetic states in parts of their phase diagram that are $h$-wave magnets \cite{Dsouza2026Fe}. 
Thus, the study of intrinsic superconductivity in AAMs becomes relevant. In AAMs, spin is not a good quantum number. Thus, we find that single-magnon processes are excellent candidates for generating superconductivity. Owing to the strong electron-magnon coupling, we predict that there can be a large enhancement of the critical temperature in regions of chemical potential where the FSs cross the boundary of the 1BZ, realizing spinless fermions at the intersections. The behavior is markedly different on the other side of the Lifshitz transition  \cite{Liu2010lifshitz, Shi2017lifshitz}, where the FSs are contained within the 1BZ. There, $T_c$ decays rapidly away from the van Hove singularity. 

We find $p_y$-wave superconductivity in the band basis, with nodes like a $d_{xy}$-wave. We interpret that in the context of noncentrosymmetric superconductors with time-reversal symmetry (TRS). The nodes are topologically nontrivial \cite{Schnyder2011NTSC, Schnyder2012NTSC, Matsuura2013NTSC, Huang2018NTSC, Changdar2025iwave}, and we find omnipresent Majorana flat bands at the edges in a ribbon geometry. These kinds of edge states can be used for quantum computation given that one finds ways to localize and manipulate them \cite{Lapp2022nodalMajorana, Lapp2025nodalMajorana}. Our focus is on providing a candidate system where they can appear intrinsically due to magnon-mediated pairing. 

We introduce the electron tight-binding model, the magnetic GS, and the spin split electron bands in Sec.~\ref{sec:electrons}. Section~\ref{sec:magnon} discusses the magnon spectrum. We derive the electron-magnon coupling and the magnon-mediated electron-electron interaction in Sec.~\ref{sec:emc}. In Sec.~\ref{sec:SC}, we solve the BCS linearized gap equation in the band basis and discuss the enhancement of the critical temperature. Section \ref{sec:singlettriplet} demonstrates the singlet-triplet mixing of the gap in the spin basis. We predict and demonstrate Majorana flat bands in Sec.~\ref{sec:edge} by calculating bulk winding numbers and the energy spectrum in a ribbon geometry. We conclude in Sec.~\ref{sec:conclusion}, and relegate some details to appendices.


\section{Spin-split electron bands} \label{sec:electrons}

\begin{figure}
    \centering
    \includegraphics[width=0.99\linewidth]{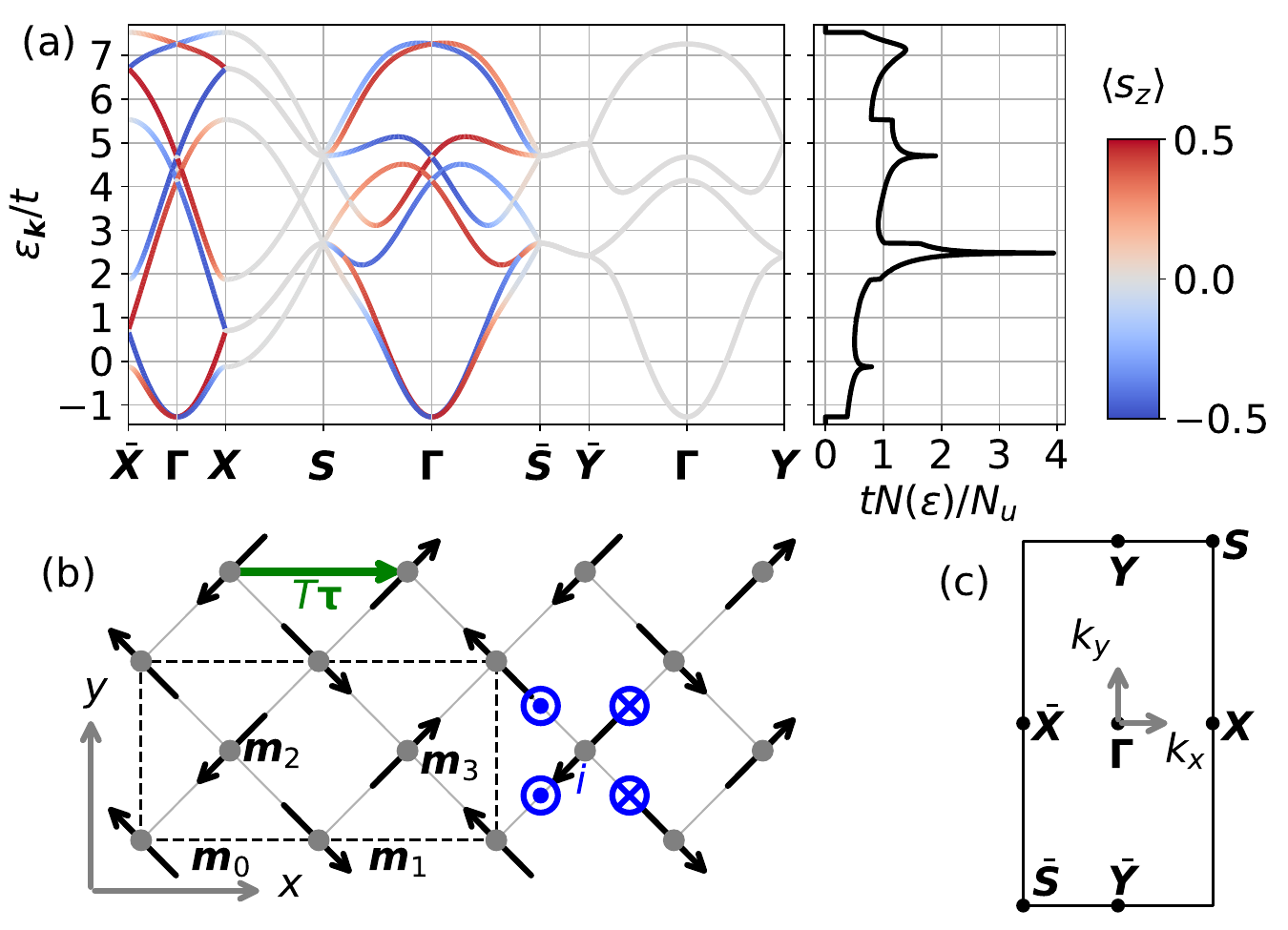}
    \caption{(a) Electron bands $\epsilon_{\boldsymbol{k}n}$ with density of states $N(\epsilon)$ in right panel. The colorbar shows the expectation value of the $z$ component of the electron spin for the bands. The bands are plotted for a path in the 1BZ. (b) The magnetic ground state on the rotated square lattice with arrows representing localized spins $\boldsymbol{S}_i$. The green arrow shows the $T\boldsymbol{\tau}$ symmetry. The magnetic unit cell is the dashed rectangle. Out-of-plane DMI vectors $\boldsymbol{D}_{i,j}$ from a site $i$ to its nearest neighbors $j$ is shown by blue arrows. (c) The 1BZ with marked high-symmetry points. The parameters are $t_2 = 0$, $t_3 = 0.2t$, $\mu= -3.7t$, $J_{sd} = 0.4t$, and $S = 5/2$.}
    \label{fig:ek}
\end{figure}

We take inspiration from the magnetic GS in CeNiAsO. However, we wish to make general predictions valid for many odd-parity-wave magnets, rather than making predictions specific to this material. For simplicity, we ignore the nonmagnetic sites, and consider a 2D model on a rotated square lattice. The GS is shown in Fig.~\ref{fig:ek}(b). It has four sublattices with classical spin directions given by $\boldsymbol{m}_0 = (-1,1)/\sqrt{2}$, $\boldsymbol{m}_1 = (1,-1)/\sqrt{2}$, $\boldsymbol{m}_2 = (-1,-1)/\sqrt{2}$, $\boldsymbol{m}_3 = (1,1)/\sqrt{2}$. The GS breaks inversion symmetry, while there is an effective TRS when combined with translation by a vector $\boldsymbol{\tau}$ which we refer to as $T\boldsymbol{\tau}$ symmetry. Thus, it has the correct symmetries to realize an AAM \cite{Hellenes2023pwave}.

To model a metallic AAM we add itinerant electrons. The electron Hamiltonian is
\begin{equation}
\label{eq:He}
    H_e = -\sum_{ i,j , \sigma} t_{i,j} c_{i\sigma}^\dagger c_{j\sigma} -\mu \sum_{i\sigma} c_{i\sigma}^\dagger c_{i\sigma} - J_{sd} \sum_{i} \boldsymbol{S}_i \cdot \boldsymbol{s}_i.
\end{equation}
Here, we separate the localized spins $\boldsymbol{S}_i$ and itinerant electrons as two degrees of freedom. The operators $c_{i\sigma}^\dagger$ and $c_{i\sigma}$ create and destroy an electron on site $i$ with spin $\sigma$, respectively. The first term in $H_e$ represents electron hopping where we consider nearest-neighbor (NN) hopping $t$, next-nearest-neighbor (NNN) hopping $t_2$, and third-nearest-neighbor (TNN) hopping $t_3$. Typically, several bands cross the Fermi level. We include longer ranged hopping to additionally explore a case with a single band crossing the Fermi level, and find that TNN hopping is sufficient to achieve this. The second term in $H_e$ is the chemical potential. The last term is a Kondo-like spin-spin exchange coupling between the localized spins and the spins of the itinerant electrons $\boldsymbol{s}_i = \sum_{\sigma\sigma'} c_{i\sigma}^\dagger \boldsymbol{\sigma}_{\sigma\sigma'} c_{i\sigma'}$, represented by the vector of Pauli matrices $\boldsymbol{\sigma}$. We set $\hbar = 1$ and lattice constant $a = 1$ throughout.

We introduce a Fourier transform (FT) to momentum space as
\begin{equation}
    c_{i,r,\sigma} = \frac{1}{\sqrt{N_u}} \sum_{\boldsymbol{k}\in \text{1BZ}} c_{\boldsymbol{k},r,\sigma} e^{i\boldsymbol{k}\cdot \boldsymbol{r}_i},
\end{equation}
where $\boldsymbol{r}_i$ is the location of lattice site $i$, $N_u$ is the number of unit cells and $r$ is the sublattice index. The unit cell, shown in Fig.~\ref{fig:ek}(b), is rectangular with length $2\sqrt{2}$ and height $\sqrt{2}$. That gives a rectangular first Brillouin zone (1BZ) with length $\pi/\sqrt{2}$ and height $\sqrt{2}\pi$. We define the high-symmetry points $\boldsymbol{\Gamma} = (0,0)$, $\boldsymbol{X} = (\pi/2\sqrt{2},0),$ $\boldsymbol{Y} = (0,\pi/\sqrt{2})$, and $\boldsymbol{S} = (\pi/2\sqrt{2},\pi/\sqrt{2})$ illustrated in Fig.~\ref{fig:ek}(c). 

We replace $\boldsymbol{S}_i$ by its mean-field value $S\boldsymbol{m}_i$, where $S$ is the length of the spin. After performing the FT, we can write the electron Hamiltonian on matrix form by defining the operator vector
\begin{equation}
    \boldsymbol{c}_{\boldsymbol{k}} = (c_{\boldsymbol{k},0,\uparrow}, c_{\boldsymbol{k},0,\downarrow}, c_{\boldsymbol{k},1,\uparrow}, c_{\boldsymbol{k},1,\downarrow}, c_{\boldsymbol{k},2,\uparrow}, c_{\boldsymbol{k},2,\downarrow}, c_{\boldsymbol{k},3,\uparrow}, c_{\boldsymbol{k},3,\downarrow})^T.
\end{equation}
We then have
\begin{equation}
    H_e = \sum_{\boldsymbol{k}} \boldsymbol{c}_{\boldsymbol{k}}^\dagger H_{\boldsymbol{k}} \boldsymbol{c}_{\boldsymbol{k}},
\end{equation}
where $H_{\boldsymbol{k}} $ is
\begin{widetext}
\begin{equation}
    \begin{pmatrix}
        -\mu + g_{k_y} & J_{sd}Se^{i\pi/4} & g_{k_x}+h(\boldsymbol{k}) & 0 & f(\boldsymbol{k}) & 0 &  f^*(\boldsymbol{k}) & 0 \\
         J_{sd}Se^{-i\pi/4} & -\mu + g_{k_y} & 0 & g_{k_x}+h(\boldsymbol{k}) & 0 & f(\boldsymbol{k}) &  0 & f^*(\boldsymbol{k}) \\
         g_{k_x}+h(\boldsymbol{k}) & 0 &  -\mu + g_{k_y} & -J_{sd}Se^{i\pi/4} & f^*(\boldsymbol{k}) & 0 & f(\boldsymbol{k}) & 0 \\
         0 & g_{k_x}+h(\boldsymbol{k}) & -J_{sd}Se^{-i\pi/4} & -\mu + g_{k_y} & 0 & f^*(\boldsymbol{k}) &  0 & f(\boldsymbol{k}) \\
         f^*(\boldsymbol{k}) & 0 & f(\boldsymbol{k}) & 0 & -\mu + g_{k_y} & J_{sd}Se^{-i\pi/4} &  g_{k_x}+h(\boldsymbol{k}) & 0 \\
         0 & f^*(\boldsymbol{k}) & 0 & f(\boldsymbol{k}) & J_{sd}Se^{i\pi/4} & -\mu + g_{k_y} &  0 & g_{k_x}+h(\boldsymbol{k}) \\
         f(\boldsymbol{k}) & 0 & f^*(\boldsymbol{k}) & 0 & g_{k_x}+h(\boldsymbol{k}) & 0 &  -\mu + g_{k_y} & -J_{sd}Se^{-i\pi/4} \\
         0 & f(\boldsymbol{k}) & 0 & f^*(\boldsymbol{k}) & 0 & g_{k_x}+h(\boldsymbol{k}) &  -J_{sd}Se^{i\pi/4} & -\mu + g_{k_y} 
    \end{pmatrix},
\end{equation}
\end{widetext}
\begin{equation}
    f(\boldsymbol{k}) = -2te^{ik_x/\sqrt{2}} \cos(k_y/2),
\end{equation}
\begin{equation}
    g_{k_x} = -2t_2 \cos(\sqrt{2}k_x), g_{k_y} = -2t_2 \cos(\sqrt{2}k_y),
\end{equation}
\begin{equation}
    h(\boldsymbol{k}) = -4t_3 \cos(\sqrt{2}k_x)\cos(\sqrt{2}k_y).
\end{equation}

We find the electron bands by numerical diagonalization,
\begin{equation}
    H_e = \sum_{\boldsymbol{k}n} \epsilon_{\boldsymbol{k}n} d_{\boldsymbol{k}n}^\dagger d_{\boldsymbol{k}n}.
\end{equation}
To analyze the bands, we also want their spin projection. We do that by defining spin component $\mu \in \{x,y,z\}$ as
\begin{equation}
    \langle s_\mu \rangle_{\boldsymbol{k}n} = \boldsymbol{v}_{\boldsymbol{k}n}^\dagger \hat{s}_\mu  \boldsymbol{v}_{\boldsymbol{k}n},
\end{equation}
where $\boldsymbol{v}_{\boldsymbol{k}n}$ is the normalized eigenvector of band $n$ and $\hat{s}_\mu$ is the matrix version of the spin operator
\begin{equation}
    \hat{s}_\mu = \frac{1}{2} I_4 \otimes \sigma_\mu = \frac{1}{2}\begin{pmatrix}
        \sigma_\mu & & & 0\\
        & \sigma_\mu & & \\
        && \sigma_\mu & \\
        0&&& \sigma_\mu
    \end{pmatrix}.
\end{equation}
Additionally, whenever we have degenerate energies, we plot the average of $\langle s_\mu \rangle_{\boldsymbol{k}n}$ over those bands.

With two electron spins and four sublattices we get the eight electron bands shown in Fig.~\ref{fig:ek}(a). We find a $p_x$-wave spin splitting of the electron bands, where only the $z$ component of the electron spin has a nonzero average. That is analogous to the spin splitting of the magnon spectrum as explored in Ref.~\cite{Maeland2026Sep}. The symmetry arguments given there to explain zero in-plane spin also apply to the electron spin. We emphasize the bands that remain nondegenerate as they approach the edge of the 1BZ. Kramer's degeneracy should apply at TRS momenta like $\boldsymbol{X}$. Thus, the only way a nondegenerate band can exist there is if it has zero spin expectation value in all directions, as we see in the band structure in Fig.~\ref{fig:ek}(a). Similar spinless fermions are seen in other models of AAMs \cite{Hellenes2023pwave, Brekke2024pwave}. We will argue that these spinless fermions enhance the critical temperature of superconductivity.

\begin{figure}
    \centering
    \includegraphics[width=0.99\linewidth]{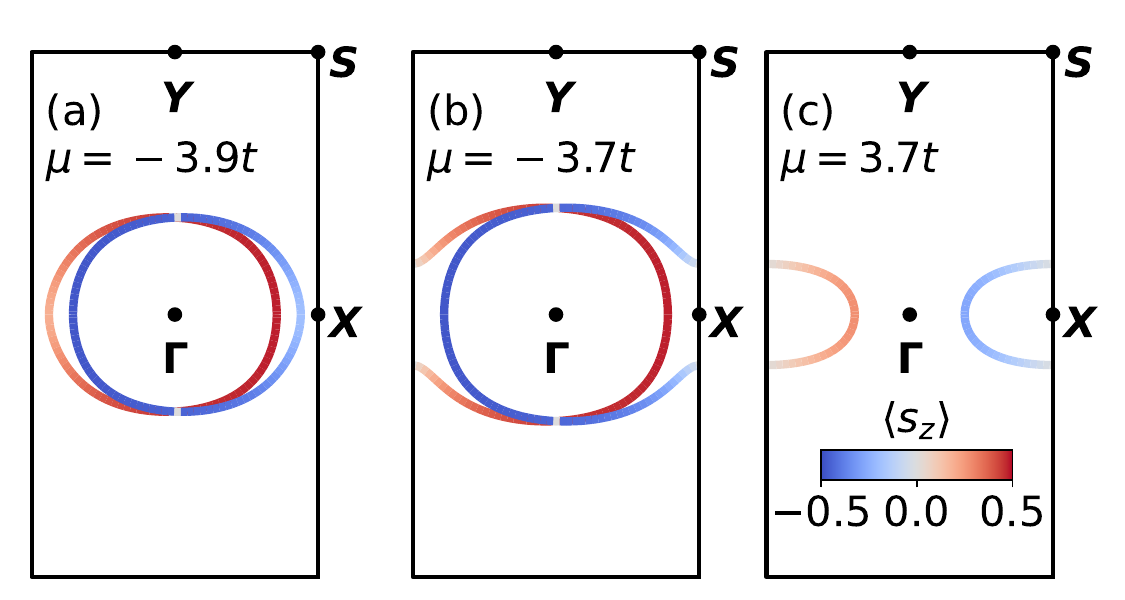}
    \caption{Three types of FSs shown within the 1BZ at three different chemical potentials. The color denotes the expectation value of the electron spin $s_z$, which has a $p_x$-wave form. The parameters are $t_2 = 0$, $t_3 = 0.2t$, $J_{sd} = 0.4t$, $S = 5/2$, (a) $\mu = -3.9t$, (b) $\mu = -3.7t$, and (c) $\mu = 3.7t$.}
    \label{fig:FS}
\end{figure}

Figure \ref{fig:ek}(a) further shows the density of states (DOS), defined as $N(\epsilon) = \sum_{\boldsymbol{k}n} \delta(\epsilon-\epsilon_{\boldsymbol{k}n})$. We compute it by the histogram method, i.e., we find the energies at a large number of discrete points evenly spaced in the 1BZ and make a histogram. This precisely finds the number of states in a small energy interval around $\epsilon$ which is the definition of the DOS.
While the largest peak in the DOS is found in the middle of the bands, we will focus on the lower and upper parts where there are two FSs and a single FS, respectively.  
The middle parts exhibit more complicated FSs, and we consider the results obtained from two FSs to be representative of the underlying physics.
In the lower and upper regions of the band structure, the FSs take three distinct forms shown in Fig.~\ref{fig:FS}. The two cases in Fig.~\ref{fig:FS}(a) and \ref{fig:FS}(b) are separated by a Lifshitz transition where the outer FS crosses the boundary of the 1BZ. In Figs.~\ref{fig:FS}(b) and \ref{fig:FS}(c) spinless fermions are visible on the FS. The choice of hopping parameters $t_2 = 0$, $t_3 = 0.2t$ can seem artificial. This is the simplest choice that gives a single nondegenerate FS, like in Fig.~\ref{fig:FS}(c). An alternative includes nonzero $t_2$ with alternating signs on the hoppings. Then, also $|t_2|>|t_3|$ can give a single nondegenerate FS. For the lower part of the spectrum, the nonzero $t_3$ has only quantitative consequences and the results we obtain there could just as well be obtained at $t_2=t_3=0$.

\section{Magnon spectrum} \label{sec:magnon}

We explored the magnetic GS and its magnons in detail in Ref.~\cite{Maeland2026Sep}. We refer to that for a discussion of the stabilization of the magnetic GS. The magnetic Heisenberg Hamiltonian is
\begin{align}
\label{eq:heisenberg}
    H_m &=\sum_{i,j} J_{i,j} \boldsymbol{S}_i \cdot \boldsymbol{S}_j + K_z \sum_i S_{iz}^2 -K\sum_i (\boldsymbol{S}_i \cdot \hat{n}_i)^2 \nonumber \\
    &+  \sum_{i,j} \frac{B_{i,j}}{S^2} (\boldsymbol{S}_i \cdot \boldsymbol{S}_j)^2 + \sum_{\langle i,j\rangle} \boldsymbol{D}_{i,j} \cdot (\boldsymbol{S}_i \times \boldsymbol{S}_j).
\end{align}
We have NN exchange $J_1$, NNN exchange $J_2$, TNN exchange $J_3$, easy-plane anisotropy $K_z$, site-dependent easy-axis anisotropies $K$ along $\hat{n}_i = \boldsymbol{m}_i$, biquadratic terms up to TNN $B_1, B_2, B_3$, and a NN Dzyaloshinskii-Moriya interaction (DMI) term. 
Since the TNN spins are all antialigned we assume an antiferromagnetic $J_3>0$. The GS in Fig.~\ref{fig:ek}(b) is not stable if $J_1$ and $J_2$ of any sign are much larger than $J_3$ \cite{Maeland2026Sep}.
The out-of-plane DMI vectors are $\boldsymbol{D}_{i,j} = \pm D \hat{z}$ with sign depending on the direction of the bond, as indicated in Fig.~\ref{fig:ek}(b). The choice $\hat{n}_i = \boldsymbol{m}_i$ essentially means that sublattices 0 and 1 have the same easy-axis, while sublattices 2 and 3 have a perpendicular easy-axis. This term breaks all continuous rotational symmetries and opens a gap in the magnon spectrum. It is convenient for our calculations to have a magnon gap, and to be able to tune it. We could also consider an easy axis along the $x$ axis on all sites by setting $\hat{n}_i = \hat{x}$. Then, we would need to rederive the magnetic GS for each considered value of $K$. Therefore, we prefer the site-dependent easy-axes $\hat{n}_i = \boldsymbol{m}_i$. Other than opening a magnon gap, the terms originating with spin-orbit coupling, namely the anisotropies and the DMI, are not essential for our model.

The magnons are bosons describing spin fluctuation around the ordered magnetic state. We obtain them using linear spin-wave theory by inserting a Holstein-Primakoff (HP) transformation in local frames that follow the classical GS \cite{HProtation_2009, RoldanMolina, RoldanMolinaHPdetails, Maeland2022Aug, Maeland2022Jun, Maeland2023AprPRL, Maeland2023DecTSC, Neumann2026pMmagnon}. The local frame is $\hat{e}_3^i = \boldsymbol{m}_i =  (\sin\theta_i\cos\phi_i, \sin\theta_i\sin\phi_i, \cos\theta_i)$, $\hat{e}_1^i=  (\cos\theta_i\cos\phi_i, \cos\theta_i\sin\phi_i, -\sin\theta_i),$ and $\hat{e}_2^i = (-\sin\phi_i, \cos\phi_i,0)$. With this definition of frame, the HP transformation is $\boldsymbol{S}_i \cdot \hat{e}_3^i = S - a_i^\dagger a_i$, $S_{i\pm} = \boldsymbol{S}_i \cdot \hat{e}_1^i \pm i \boldsymbol{S}_i \cdot \hat{e}_2^i$, $S_{i+} \approx \sqrt{2S}~a_i, S_{i-}  \approx \sqrt{2S}~a_i^\dagger$. The bosonic operators $a_i^{\dagger}$ and $a_i$ create and destroy a magnon on site $i$, respectively.

\begin{figure}
    \centering
    \includegraphics[width=\linewidth]{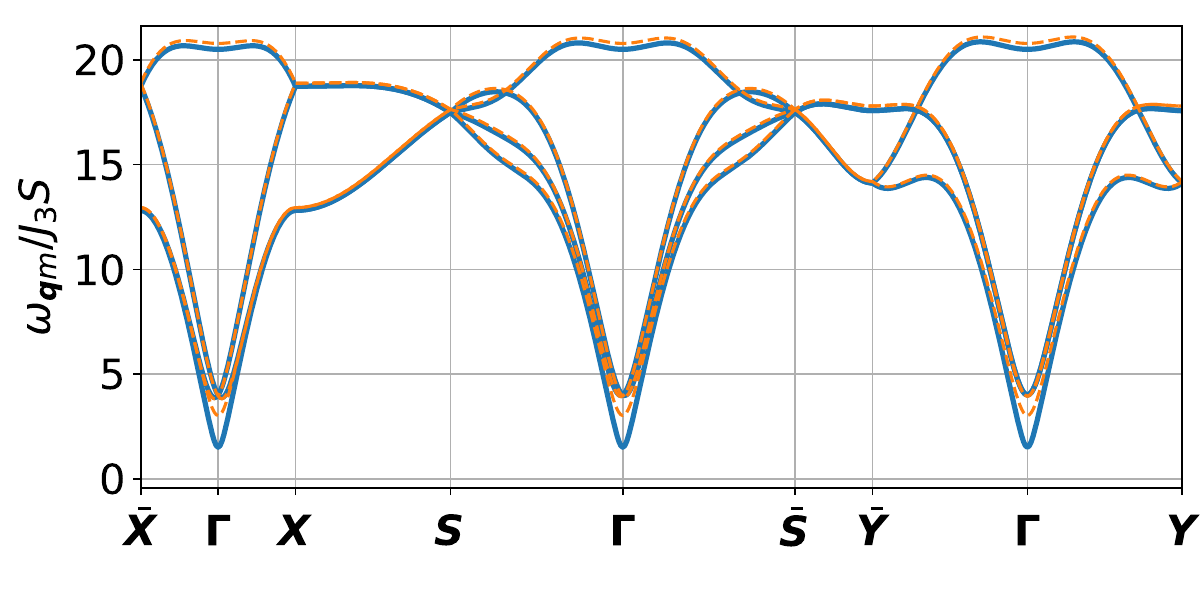}
    \caption{Magnon spectrum $\omega_{\boldsymbol{q}m}$ for two parameter sets in blue solid and orange dashed lines. Parameter set blue is $J_1 = -0.2J_3$, $J_2 = 0.2J_3$, $B_1 = 0.5J_3$, $B_2 = -0.2J_3$, $B_3 = -0.1J_3$, $K = 0.05J_3$, $K_z = 0.2J_3$, and $D=0$. Parameter set orange is $K = 0.2J_3$, $K_z = 0$, $D=0.01J_3$, and otherwise the same. Choosing $J_3 = 0.001t$ and $S=5/2$, the magnons gap is $\omega_0 \approx 0.0038t$ for parameter set blue and $\omega_0 \approx 0.0076t$ for parameter set orange. The maximum magnon energy is $\omega_c \approx 0.052t$ for parameter set blue and $\omega_c \approx 0.053t$ for parameter set orange.}
    \label{fig:wmagnon}
\end{figure}



As detailed in Ref.~\cite{Maeland2026Sep}, an FT $a_i = (1/N_u) \sum_{\boldsymbol{q}} e^{i\boldsymbol{q}\cdot \boldsymbol{r}_i} a_{\boldsymbol{q}}^{(r)}$ leads to a matrix description of the magnons to second order in magnon operators. This can be diagonalized numerically by a paraunitary transformation matrix \cite{COLPA} 
\begin{equation}
\label{eq:ColpaT}
    T_{\boldsymbol{q}} = \begin{pmatrix} U_{\boldsymbol{q}} & V_{-\boldsymbol{q}}^* \\ V_{\boldsymbol{q}} & U_{-\boldsymbol{q}}^*    \end{pmatrix}.
\end{equation}
Then, the original sublattice magnons are transformed to the long-lived magnons as
\begin{align}
    a_{\boldsymbol{q}}^{(r)} =& \sum_{m = 1}^{4} \bqty{(U_{\boldsymbol{q}}^\dagger)_{r,m} b_{\boldsymbol{q},m} -(V_{\boldsymbol{q}}^\dagger)_{r,m} b_{-\boldsymbol{q},m}^\dagger }, \\
    a_{-\boldsymbol{q}}^{(r)\dagger} =& \sum_{m = 1}^{4} \bqty{-(V_{-\boldsymbol{q}}^T)_{r,m} b_{\boldsymbol{q},m} +(U_{-\boldsymbol{q}}^T)_{r,m} b_{-\boldsymbol{q},m}^\dagger }.
\end{align}
Finally, the magnon Hamiltonian is
\begin{equation}
    H_m = \sum_{\boldsymbol{q}}\sum_{m=1}^4 \omega_{\boldsymbol{q}m} b_{\boldsymbol{q}m}^\dagger b_{\boldsymbol{q}m},
\end{equation}
where $\omega_{\boldsymbol{q}m}$ are the four magnon bands plotted in Fig.~\ref{fig:wmagnon}.

\section{Electron-magnon coupling and magnon-mediated electron-electron interaction} \label{sec:emc}

To get the electron bands we replaced the spin by its classical value $\boldsymbol{S}_i = S\boldsymbol{m}_i$ in $H_e$. If we now include the magnon corrections to the spin via the HP transformation, we get the electron-magnon coupling (EMC) from $- J_{sd} \sum_{i\sigma\sigma'} \boldsymbol{S}_i \cdot c_{i\sigma}^\dagger \boldsymbol{\sigma}_{\sigma\sigma'} c_{i\sigma'}$. The EMC is \cite{Maeland2023AprPRL, Maeland2023DecTSC}
\begin{align}
\label{eq:Hem_i}
    H_{\text{em}} &= -J_{sd}\sqrt{\frac{S}{2}} \sum_{i\sigma} [e^{-i\sigma\phi_i}(\cos\theta_i-\sigma)a_i c_{i\sigma}^\dagger c_{i,-\sigma} + \text{H.c.}] \nonumber\\
    &+J_{sd}\sqrt{\frac{S}{2}}\sum_{i\sigma}(\sigma \sin\theta_i a_i c_{i\sigma}^\dagger c_{i\sigma} + \text{H.c.})  .
\end{align}
Inserting the FT to momentum space we get
\begin{equation}
     H_{\text{em}} = \sum_{\boldsymbol{kq}}\sum_{r\sigma\sigma'}( g_r^{\sigma\sigma'} a_{\boldsymbol{q}}^{(r)} c_{\boldsymbol{k}+\boldsymbol{q},r,\sigma}^\dagger c_{\boldsymbol{k},r,\sigma'} + \text{H.c.}),
\end{equation}
where
\begin{equation}
    g_r^{\sigma\sigma} = J_{sd} \sqrt{\frac{S}{2N_u}} \sigma \sin\theta_r,
\end{equation}
\begin{equation}
    g_r^{\sigma,-\sigma} = -J_{sd} \sqrt{\frac{S}{2N_u}} e^{-i\sigma\phi_r}(\cos\theta_r-\sigma).
\end{equation}
We now insert the diagonalization of the magnons, write out the Hermitian conjugate and shift some summation variables to get
\begin{align}
     H_{\text{em}} &= \sum_{\boldsymbol{kq}}\sum_{r\sigma\sigma'}[ g_r^{\sigma\sigma'} (U_{\boldsymbol{q},rm}^\dagger b_{\boldsymbol{q}m} - V_{\boldsymbol{q},rm}^\dagger b_{-\boldsymbol{q},m}^\dagger) \nonumber\\
     &+ g_r^{\sigma'\sigma*} (-V_{-\boldsymbol{q},rm}^T b_{\boldsymbol{q}m} + U_{-\boldsymbol{q},rm}^T b_{-\boldsymbol{q},m}^\dagger)] c_{\boldsymbol{k}+\boldsymbol{q},r,\sigma}^\dagger c_{\boldsymbol{k},r,\sigma'}.
\end{align}
Next we diagonalize the electrons via $c_{\boldsymbol{k}r\sigma} = \sum_n v_{\boldsymbol{k}nr\sigma} d_{\boldsymbol{k}n}$ to obtain
\begin{equation}
     H_{\text{em}} = \sum_{\boldsymbol{kq}}\sum_{mnn'}( g_{\boldsymbol{k}+\boldsymbol{q},\boldsymbol{k}}^{(1)mnn'} b_{\boldsymbol{q}m} + g_{\boldsymbol{k}+\boldsymbol{q},\boldsymbol{k}}^{(2)mnn'}b_{-\boldsymbol{q},m}^\dagger)   d_{\boldsymbol{k}+\boldsymbol{q},n}^\dagger d_{\boldsymbol{k}n'},
\end{equation}
\begin{equation}
    g_{\boldsymbol{k}+\boldsymbol{q},\boldsymbol{k}}^{(1)mnn'} = \sum_{r \sigma\sigma'} (g_r^{\sigma\sigma'} U_{\boldsymbol{q},rm}^\dagger - g_r^{\sigma'\sigma*}V_{-\boldsymbol{q},rm}^T)v_{\boldsymbol{k}+\boldsymbol{q},n,r,\sigma}^* v_{\boldsymbol{k},n',r,\sigma'},
\end{equation}
\begin{equation}
    g_{\boldsymbol{k}+\boldsymbol{q},\boldsymbol{k}}^{(2)mnn'} = \sum_{r \sigma\sigma'} (g_r^{\sigma'\sigma*}U_{-\boldsymbol{q},rm}^T  -g_r^{\sigma\sigma'} V_{\boldsymbol{q},rm}^\dagger )v_{\boldsymbol{k}+\boldsymbol{q},n,r,\sigma}^* v_{\boldsymbol{k},n',r,\sigma'}.
\end{equation}

Based on this EMC, we derive an effective electron-electron interaction mediated by the magnons via the Schrieffer-Wolff transformation \cite{Bardeen1955Pines, Schrieffer1966Wolff, Maeland2023AprPRL}. We then focus on zero-momentum pairing along the lines of BCS theory \cite{BCS}. This is the most common and stable form of superconductivity, so we leave the exploration of more exotic states outside the scope of the paper. The BCS interaction is 
\begin{equation}
    H_{\text{BCS}} = \sum_{\boldsymbol{k}\boldsymbol{k}' }\sum_{nn'} V_{\boldsymbol{k}'\boldsymbol{k}}^{n' n} d_{\boldsymbol{k}',n'}^\dagger d_{-\boldsymbol{k}',n'}^\dagger d_{-\boldsymbol{k},n} d_{\boldsymbol{k},n}.
\end{equation}
On the FS, we have
\begin{equation}
     V_{\boldsymbol{kk}'}^{n n'}  = -\frac{1}{2} \sum_m \pqty{ \frac{g_{\boldsymbol{k},\boldsymbol{k}'}^{(1)mnn'} g_{-\boldsymbol{k},-\boldsymbol{k}'}^{(2)mn n'}}{\omega_{\boldsymbol{k}-\boldsymbol{k}',m}} + \frac{g_{\boldsymbol{k},\boldsymbol{k}'}^{(2)mnn'} g_{-\boldsymbol{k},-\boldsymbol{k}'}^{(1)mn n'}}{\omega_{\boldsymbol{k}'-\boldsymbol{k},m}} }.
\end{equation}
Now, introduce the symmetrized interaction \cite{Sigrist, Maeland2023AprPRL}
\begin{equation}
    \Bar{V}_{\boldsymbol{k}'\boldsymbol{k}}^{n' n} = \frac{1}{2}(V_{\boldsymbol{k}',\boldsymbol{k}}^{n' n}-V_{-\boldsymbol{k}',\boldsymbol{k}}^{n' n}-V_{\boldsymbol{k}',-\boldsymbol{k}}^{n' n}+V_{-\boldsymbol{k}',-\boldsymbol{k}}^{n' n}),
\end{equation}
so that it is odd in the momentum indices, as required by Pauli exchange statistics. Then,
\begin{equation}
    H_{\text{BCS}} = \frac{1}{2}\sum_{\boldsymbol{k}\boldsymbol{k}' }\sum_{nn'} \Bar{V}_{\boldsymbol{k}'\boldsymbol{k}}^{n' n} d_{\boldsymbol{k}',n'}^\dagger d_{-\boldsymbol{k}',n'}^\dagger d_{-\boldsymbol{k},n} d_{\boldsymbol{k},n}.
\end{equation}

\section{Nodal superconductivity} \label{sec:SC}

BCS theory is a mean field theory where one introduces the superconducting gap function $\Delta_{\boldsymbol{k}n} = \sum_{\boldsymbol{k}' n'} \bar{V}_{\boldsymbol{k}\boldsymbol{k}'}^{nn'} \langle d_{-\boldsymbol{k}'n'}d_{\boldsymbol{k}'n'}\rangle$ into the BCS interaction. Assuming weak fluctuations, the Hamiltonian is then quadratic in electron operators. By diagonalization, its bands are $\pm E_{\boldsymbol{k}n} = \pm\sqrt{\epsilon_{\boldsymbol{k}n}^2 + |\Delta_{\boldsymbol{k}n}|^2}$. Minimization of the free energy yields the gap equation \cite{SFsuperconductivity}
\begin{equation}
    \Delta_{\boldsymbol{k}n} = -\sum_{\boldsymbol{k}'n'} \Bar{V}_{\boldsymbol{kk}'}^{n n'} \Delta_{\boldsymbol{k}'n'} \chi_{\boldsymbol{k}'n'},
\end{equation}
\begin{equation}
    \chi_{\boldsymbol{k}n} = \frac{1}{2E_{\boldsymbol{k}n}} \tanh{\frac{\beta E_{\boldsymbol{k}n}}{2}},
\end{equation}
where $\beta = 1/k_B T$ is the inverse temperature.
We can linearize the gap equation close to the critical temperature $T_c$ by setting $E_{\boldsymbol{k}n} = |\epsilon_{\boldsymbol{k}n}|$. The susceptibility $\chi_{\boldsymbol{k}n}$ is peaked at the FS of band $n$, which justifies an FS average. The FS average allows us to integrate the perpendicular momentum direction $k_\perp$ as an energy integral. The FS averaged, linearized gap equation is \cite{Maeland2024Thesis, Brekke2023Aug}
\begin{equation}
\label{eq:gapeq}
    \lambda \Delta_{k_\parallel n} = -\sum_{k'_\parallel n'} N_{k'_\parallel n'} \Bar{V}_{k_\parallel k'_\parallel}^{n n'} \Delta_{k'_\parallel n'},
\end{equation}
where $k_\parallel$ is the momentum parallel to the FS and the DOS factor is $N_{k_\parallel n} = N_u S_{\text{FS},n} v_{k_\parallel n}^{-1} /A_{\text{BZ}} N_{\text{samp},n}$. We sample $N_{\text{samp},n}$ evenly spaced points on the FS of band $n$ with length $S_{\text{FS},n}$. The area of the 1BZ is $A_{\text{BZ}}$. The slope of the electron band perpendicular to the FS is $v_{k_\parallel n} = |\partial \epsilon_{\boldsymbol{k}n}/\partial k_\perp|$. On the level of the FS average, the band index is uniquely determined by the momentum, and so from now on we drop the band index when discussing the gap function. We only consider gaps opening in the bands that have FSs. Note that we ignore Cooper pairs where the electrons come from different bands. When limiting to zero-momentum Cooper pairing, this is only possible in a small region around the nodes at $k_x = 0$ in Figs.~\ref{fig:FS}(a) and \ref{fig:FS}(b). We are in the limit with much greater spin splitting than the maximum magnon energy, so pairing of electrons from different bands has a very small phase space for attractive interactions.

We find the $N_{\text{samp}}$ discrete points on the FS equidistant with a distance $0.05$ and make sure the value of $\lambda$ has converged compared to finer spacing. In the cases where the FS crosses the edge of the 1BZ at four points, we include two points on the edge at opposite momenta and do not include the other two. This is because only half the edge of the 1BZ belongs to the 1BZ. If we instead only let the sampled points approach, but not touch, the edge of the 1BZ, much finer spacing is needed for $\lambda$ to converge. This indicates that the points on the edge of the 1BZ are very significant for the superconducting pairing.

We solve the linearized gap equation as an eigenvalue problem. The dimensionless coupling $\lambda$ is the largest eigenvalue. The corresponding eigenvector provides the momentum dependence of the preferred gap function $\Delta_{k_\parallel}$. The BCS estimate of the critical temperature is $k_B T_c \approx 1.13 \omega_c e^{-1/\lambda}$, where $\omega_c$ is the maximum magnon energy \cite{BCS}. The BCS estimate of $T_c$ is exponentially dependent on our choice of material parameter via $\lambda$. Hence, relative values are more significant than the absolute prediction of $T_c$ in kelvin. 

As we consider a TRS noncentrosymmetric system, the gap function can be written as $\Delta_{\boldsymbol{k}} = \Tilde{\Delta}_{\boldsymbol{k}}e^{i\phi_{\boldsymbol{k}}}e^{i\theta}$ where $\Tilde{\Delta}_{\boldsymbol{k}}$ is even in momentum and $e^{i\phi_{\boldsymbol{k}}}$ is odd in momentum. The factor $e^{i\theta}$ is momentum independent and represents the overall free choice of global gauge of the gap function. If $\Tilde{\Delta}_{\boldsymbol{k}}$ can be chosen real, the superconducting state is TRS \cite{Scheurer2016NCSTSC}. The factor $e^{i\phi_{\boldsymbol{k}}}$ (note the opposite sign convention compared to Ref.~\cite{Scheurer2016NCSTSC}) is defined as $\boldsymbol{v}_{\boldsymbol{k}} = e^{-i\phi_{\boldsymbol{k}}} \Theta \boldsymbol{v}_{-\boldsymbol{k}}$, where $\Theta$ represents all parts of the time-reversal operator, except the part that flips the momentum. We describe how to calculate it from the numerically obtained eigenvectors in Appendix \ref{app:sewing}. These kinds of eigenstate overlaps are called sewing matrices \cite{Fang2012sewing, Gawedzki2017sewing, Ahn2019sewing}. While we consider only the diagonal component, we will refer to $e^{i\phi_{\boldsymbol{k}}}$ as the sewing matrix. The sewing matrix is gauge dependent, and so the same applies to the odd-parity gap $\Delta_{\boldsymbol{k}}$. Meanwhile, $\Tilde{\Delta}_{\boldsymbol{k}}$ is gauge independent \cite{Scheurer2016NCSTSC}. 

We choose the gauge of the electron eigenvectors by making the first element real and positive at all momenta \cite{Maeland2025Jun, Maeland2026Nov, Maeland2025Dec}. We refer to this as the odd-parity gauge when solving the gap equation on the form in Eq.~\eqref{eq:gapeq}. Another gauge choice can eliminate the factor $e^{i\phi_{\boldsymbol{k}}}$ and search directly for the even-parity gap $\Tilde{\Delta}_{\boldsymbol{k}}$. Then, one defines $\boldsymbol{v}_{-\boldsymbol{k}} = \Theta \boldsymbol{v}_{\boldsymbol{k}}$, giving an even-parity form of the interaction $\Tilde{V}_{\boldsymbol{k}'\boldsymbol{k}}$. We refer to this as the time-reversed gauge \cite{Dsouza2026KL}. The relation between the odd-parity interaction in the odd-parity gauge, and the even-parity interaction in the time-reversed gauge is 
\begin{equation}
      \Bar{V}_{\boldsymbol{k}'\boldsymbol{k}} = e^{i(\phi_{\boldsymbol{k}'}-\phi_{\boldsymbol{k}})}  \Tilde{V}_{\boldsymbol{k}'\boldsymbol{k}}.
\end{equation}
We then get a gap equation
\begin{equation}
\label{eq:gapeqTR}
    \lambda \tilde{\Delta}_{k_\parallel n} = -\sum_{k'_\parallel n'} N_{k'_\parallel n'} \tilde{V}_{k_\parallel k'_\parallel}^{n n'} \tilde{\Delta}_{k'_\parallel n'}.
\end{equation}
It has the same eigenvalue $\lambda$ as Eq.~\eqref{eq:gapeq}, and directly finds the gauge-independent part of the gap function.

\begin{figure}
    \centering
    \includegraphics[width=0.9\linewidth]{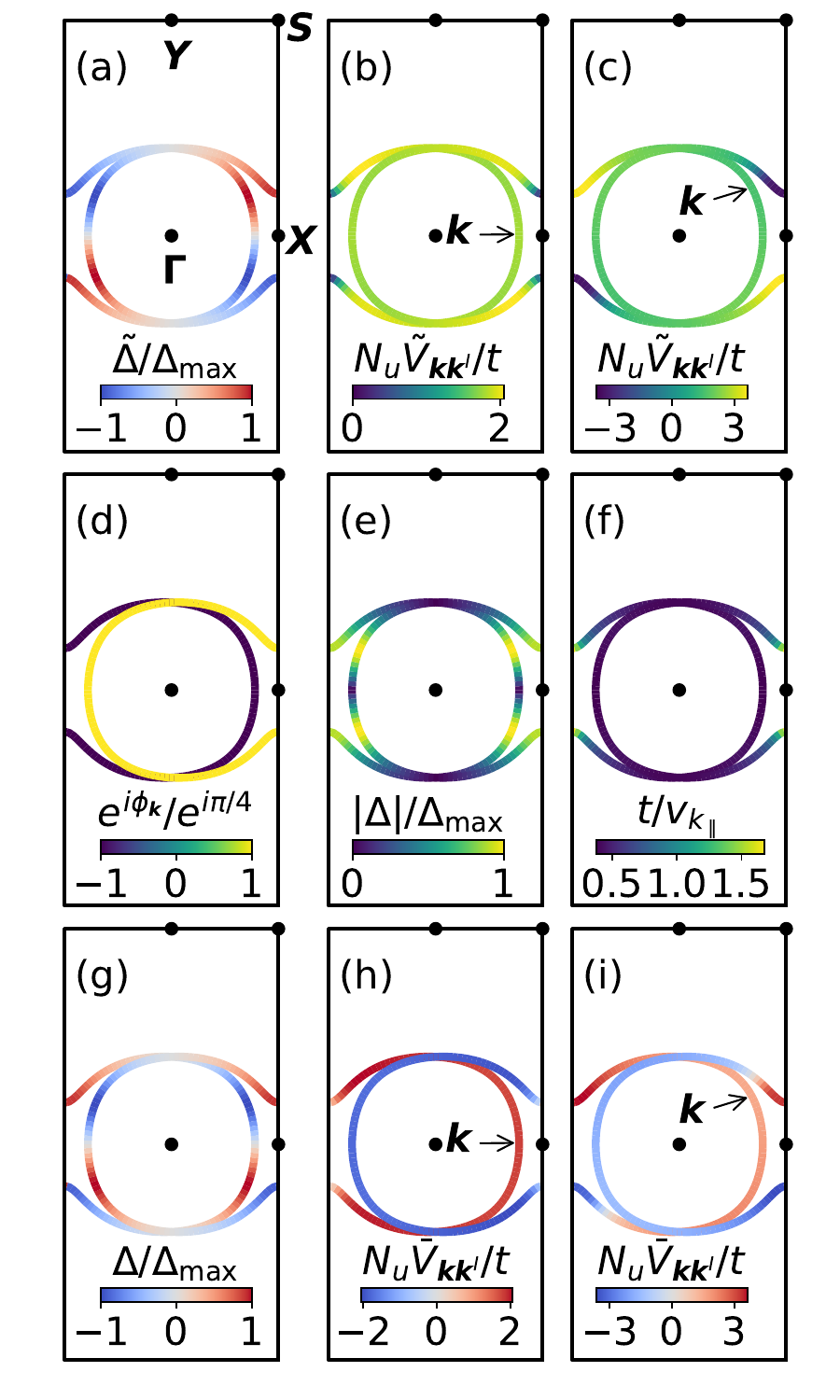}
    \caption{(a) Even-parity part of band-basis gap $\Tilde{\Delta}_{\boldsymbol{k}}$ shown on the FS within the 1BZ. We show normalized gaps by dividing by their maximum absolute value $\Delta_{\text{max}}$. (b),(c) The even-parity magnon-mediated electron-electron interaction $\Tilde{V}_{\boldsymbol{k}\boldsymbol{k}'}$ shown on the FS as a fucntion of $\boldsymbol{k}'$ with $\boldsymbol{k}$ kept fixed at the indicated point. (d) The odd-parity sewing matrix $e^{i\phi_{\boldsymbol{k}}}$ takes the values $\pm e^{i\pi/4}$ depending on the FS segment. (e) The absolute value of the band basis gap function. (f) The inverse slope of the bands perpendicular to the FS. (g) Odd-parity band-basis gap is equal to $\Tilde{\Delta}_{\boldsymbol{k}}e^{i\phi_{\boldsymbol{k}}}e^{i\theta}$, here choosing the global gauge $e^{i\theta} = e^{-i\pi/4}$ so that the gap is real. (h) Odd-parity interaction $\Bar{V}_{\boldsymbol{k}\boldsymbol{k}'}$ shown on the FS as a function of $\boldsymbol{k}'$ with $\boldsymbol{k}$ kept fixed at the indicated point. The electron parameters are the same as Fig.~\ref{fig:ek} and the magnon parameters are set to those of the blue curves in Fig.~\ref{fig:wmagnon}.  }
    \label{fig:DTwD}
\end{figure}

For all types of FSs, we get that $\Tilde{\Delta}_{\boldsymbol{k}}$ takes a $d_{xy}$-wave form, exemplified in Fig.~\ref{fig:DTwD}(a). The gap is real, so TRS is preserved. Meanwhile, the odd-parity gap $\Delta_{\boldsymbol{k}}$ takes a $p_y$-wave form, though with additional non-sign-changing nodes appearing at $k_x = 0$. Figure~\ref{fig:DTwD}(g) shows $\Delta_{\boldsymbol{k}}$. The nodes at $k_x = 0$ are best understood from the fact that $\Tilde{\Delta}_{\boldsymbol{k}}$ is $d_{xy}$ wave. The odd-parity factor $e^{i\phi_{\boldsymbol{k}}}$ is momentum independent along separate FS segments, taking the values $\pm e^{i\pi/4}$ in a $p_x$-wave fashion as seen in Fig.~\ref{fig:DTwD}(d). Therefore, $\Delta_{\boldsymbol{k}}$ can also be chosen real, and we can view it as $\mp d_{xy} \times p_x$-wave with the signs referring to the inner and out FSs.

Figures \ref{fig:DTwD}(b) and \ref{fig:DTwD}(c) show the even-parity interaction in the time-reversed gauge. We plot $\Tilde{V}_{\boldsymbol{k}\boldsymbol{k}'}$ as a function of $\boldsymbol{k}'$ at two chosen fixed values of $\boldsymbol{k}$. In Fig.~\ref{fig:DTwD}(b), we show the case with $\boldsymbol{k}$ placed in one of the nodes of the gap. There, the interaction is repulsive on the entire FS, which is not advantageous for superconductivity. We however see stronger repulsion at certain values of $\boldsymbol{k}'\neq \boldsymbol{k}$ compared to at $\boldsymbol{k}'=\boldsymbol{k}$. In such situations, nontrivial gap solutions can exist \cite{LeraandMaeland2025Feb, Maeland2024Thesis, SunMaeland2023Aug, SunMaeland2024Mar}, but it is not surprising that the gap is zero at this momentum. In Fig.~\ref{fig:DTwD}(c) we move $\boldsymbol{k}$ close to the maximum absolute value of the gap, as shown in Fig.~\ref{fig:DTwD}(e). While we still have repulsion for $\boldsymbol{k}'=\boldsymbol{k}$, there is a stronger attraction when moving $\boldsymbol{k}'$ to the outer FS. For other values of $\boldsymbol{k}'\neq \boldsymbol{k}$ there is stronger repulsion than the one for $\boldsymbol{k}'=\boldsymbol{k}$. We see that the gap perfectly chooses signs to take advantage of both the attraction with $\Tilde{\Delta}_{\boldsymbol{k}}$ and $\Tilde{\Delta}_{\boldsymbol{k}'}$ having the same sign, and repulsion, with $\Tilde{\Delta}_{\boldsymbol{k}}$ and $\Tilde{\Delta}_{\boldsymbol{k}'}$ having opposite sign. This explains why we have nodal superconductivity.

We plot the odd-parity interaction in the odd-parity gauge in Figs.~\ref{fig:DTwD}(h) and \ref{fig:DTwD}(i). Similar arguments can be made here to understand why the odd-parity gap $\Delta_{\boldsymbol{k}}$ takes the form it does in Fig.~\ref{fig:DTwD}(g), though the non-sign-changing nodes at $k_x = 0$ are more difficult to explain in the odd-parity gauge than in the time-reversed gauge. 

Figure \ref{fig:DTwD}(f) shows the inverse slope of the electron bands perpendicular to the FS, which enters into the gap equations via the DOS factor. When we compare to the absolute value of the gap in Fig.~\ref{fig:DTwD}(e) we see that the gap is not maximal where the DOS contribution is largest. This is understood from the fact that the magnon-mediated interaction is mostly repulsive when $\boldsymbol{k}' \approx \boldsymbol{k}$, such that a large DOS is not always good for superconductivity. In this superconductor, we do not expect $\lambda$ to simply follow the DOS due to the complicated anisotropic interaction. 

Precise angle-resolved photoemission spectroscopy measurements can strongly indicate the presence of nodes like the ones we predict for the absolute value of the gap in Fig.~\ref{fig:DTwD}(e) \cite{Changdar2025iwave}. Furthermore, we predict a V-shaped DOS in the superconducting phase due to the nodes, which can be observed with scanning tunneling spectroscopy \cite{Strohmeier2026VSTS}. Nodal superconductors are typically more prone to disorder, so the system needs to be in the clean limit in order for our predictions to be accurate \cite{SFsuperconductivity}.

\begin{figure}
    \centering
    \includegraphics[width=\linewidth]{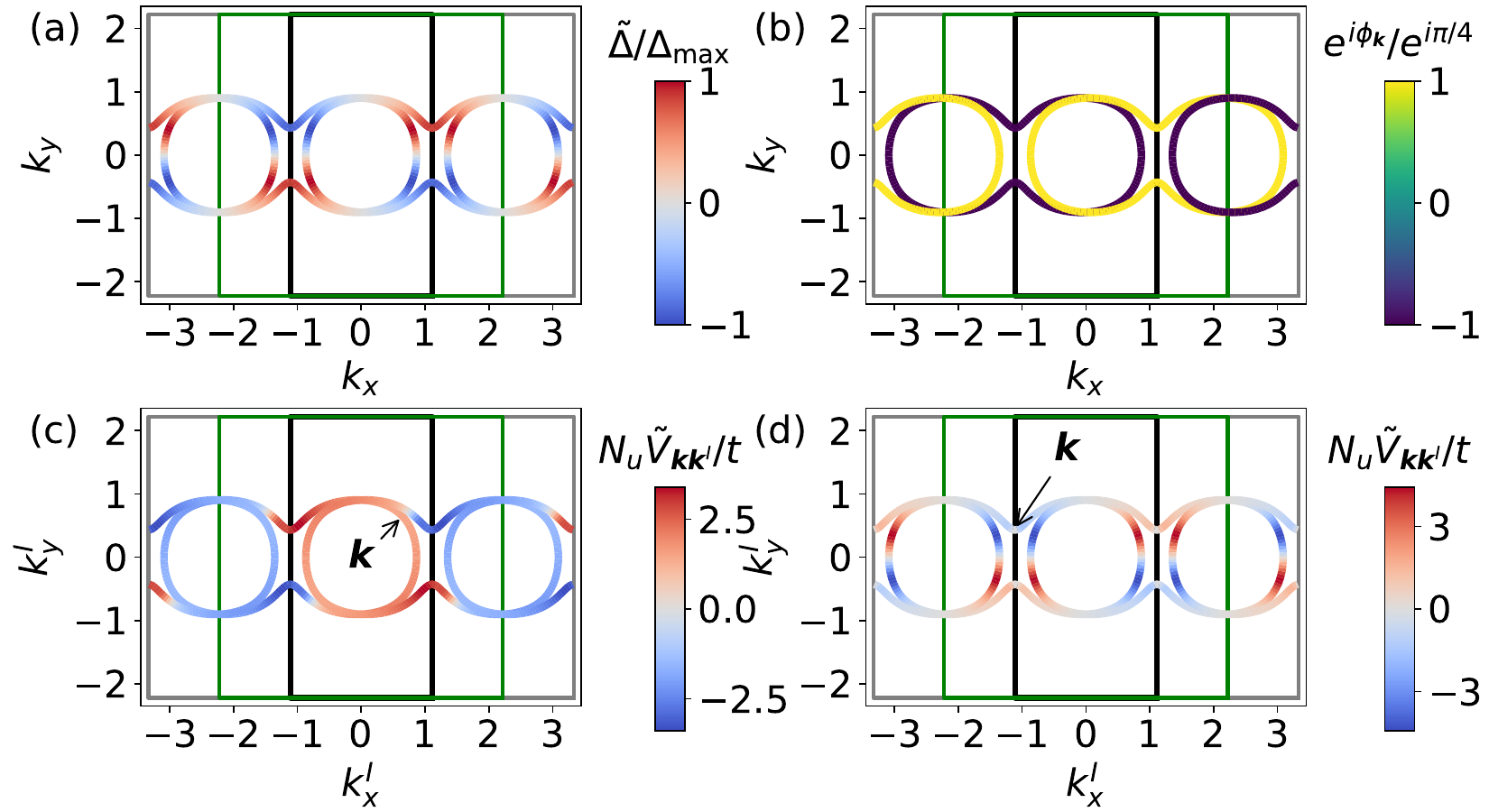}
    \caption{Antiperiodic functions shown on the FS in the extended zone scheme. The 1BZ is shown in black, the extended Brillouin zone (EBZ) in green, and the two neighboring Brillouin zones in gray. (a) Even-parity part of band-basis gap $\Tilde{\Delta}_{\boldsymbol{k}}$ normalized by its maximum absolute value. (b) The odd-parity factor $e^{i\phi_{\boldsymbol{k}}}$ divided by $e^{i\pi/4}$. (c),(d) The even-parity interaction $\Tilde{V}_{\boldsymbol{k}\boldsymbol{k}'}$ as a function of $\boldsymbol{k}'$ with $\boldsymbol{k}$ kept fixed at the indicated point. The parameters are the same as Fig.~\ref{fig:DTwD}.  }
    \label{fig:D3BZ}
\end{figure}

There is one particular behavior in Figs.~\ref{fig:DTwD}(a)--(d) that we need to resolve. We generally expect periodicity with the 1BZ, but these function are clearly antiperiodic on the edges, i.e., they obey $F(\boldsymbol{k}) = -F(\boldsymbol{k}+\boldsymbol{G}_x)$, where $\boldsymbol{G}_x = (\pi/\sqrt{2},0)$ is a reciprocal lattice vector. The remaining functions in Figs.~\ref{fig:DTwD}(e)--(i) are periodic, with $F(\boldsymbol{k}) = F(\boldsymbol{k}+\boldsymbol{G}_x)$. Also, all functions are periodic in the $y$-direction. In Fig.~\ref{fig:D3BZ}, we consider an extended zone scheme, where we include the 1BZ, and its two neighbors in the $x$-direction. We there confirm the antiperiodicity $F(\boldsymbol{k}) = -F(\boldsymbol{k}+\boldsymbol{G}_x)$ for the gap $\Tilde{\Delta}_{\boldsymbol{k}}$, the sewing matrix $e^{i\phi_{\boldsymbol{k}}}$, and the even-parity interaction $\Tilde{V}_{\boldsymbol{k}\boldsymbol{k}'}$. Thus, the functions are periodic in an extended Brillouin zone (EBZ) shown in green, with both length and width being $\sqrt{2}\pi$. We interpret this as arising from the antiperiodicity of $e^{i\phi_{\boldsymbol{k}}}$ related to an antiperiodicity of the electron eigenstates. 

While all observable properties should be periodic with the 1BZ, there is nothing forcing eigenstates to be periodic. Thus, it will depend on gap symmetry whether it is $\Tilde{\Delta}_{\boldsymbol{k}}$ or $\Delta_{\boldsymbol{k}}$ that is antiperiodic. 
The gaps $\Tilde{\Delta}_{\boldsymbol{k}}$ and $\Delta_{\boldsymbol{k}}$ have the same absolute value $|\Delta_{\boldsymbol{k}}|$, which is periodic.
If $\Tilde{\Delta}_{\boldsymbol{k}}$ had been $s$-wave, as we would expect from, e.g., phonon-mediated pairing \cite{Maeland2025Jun, Maeland2026Nov, Maeland2025Dec}, $\Tilde{\Delta}_{\boldsymbol{k}}$ would be periodic while $\Delta_{\boldsymbol{k}}$ would be antiperiodic. This antiperiodic behavior was also found in Ref.~\cite{Schrieffer1989Jun}, where they study high-$T_c$ superconductivity in the context of a spin-density wave that acts like antiferromagnetic order. This reduces the size of the 1BZ, and they find an antiperiodic $d$-wave gap function in the extended zone scheme. The antiperiodic gap function is explained by intersublattice superconducting pairing, leading to the gap having the periodicity of the original lattice, not the same periodicity as the spin-density wave. Below, we study our gap in real space. There, we find a similar behavior in our case, where the pairing can be understood as dominated by pairing between the sublattices related by the $T\boldsymbol{\tau}$ symmetry.

\begin{figure}
    \centering
    \includegraphics[width=\linewidth]{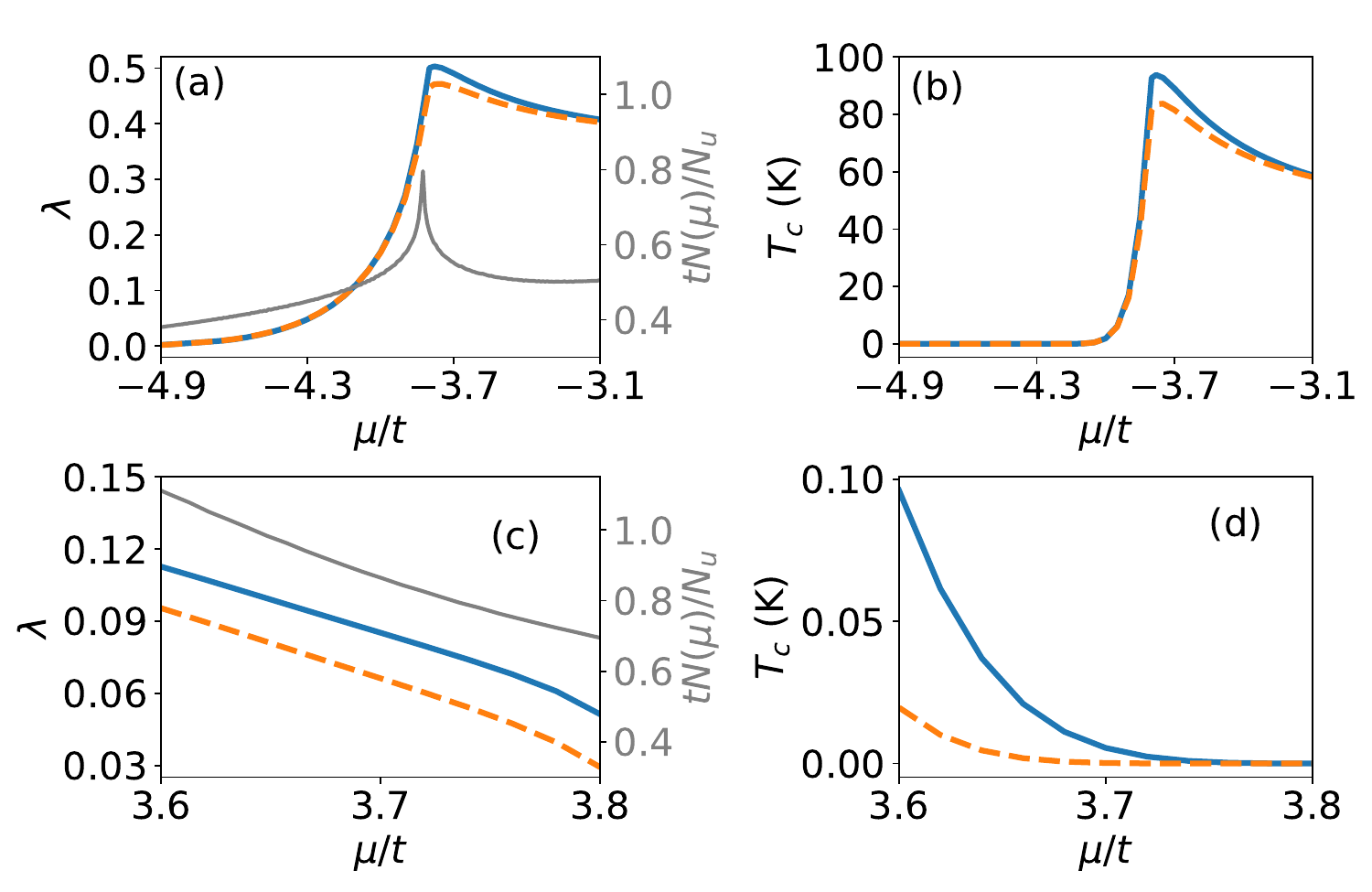}
    \caption{(a) Dimensionless coupling $\lambda$ and (b) critical temperature $T_c$ as a function of chemical potential in the two-FS case. (c) $\lambda$ and (d) $T_c$ as a function of chemical potential in the one-FS case. In (a) and (c) we plot the density of states $N(\epsilon=\mu)$ in gray on the right $y$ axis. The parameters are $t_2 = 0$, $t_3 = 0.2t$, $J_{sd} = 0.4t$, and $S = 5/2$. Blue solid and orange dashed lines correspond to the two magnon parameter sets in Fig.~\ref{fig:wmagnon}, with the same color code. To get $T_c$ in kelvin, we set $t = 1$~eV.}
    \label{fig:lammu}
\end{figure}

Figure \ref{fig:D3BZ}(d) gives maybe the best understanding of why $\Tilde{\Delta}_{\boldsymbol{k}}$ is $d_{xy}$-wave. If there is a nonzero gap at the intersection between the FS and the 1BZ edge, the interaction strongly prefers $\Tilde{\Delta}_{\boldsymbol{k}}$ to be $d_{xy}$-wave. With $\boldsymbol{k}$ fixed to this intersection, we see the strongest interaction as a function of $\boldsymbol{k}'$ among the choices of $\boldsymbol{k}$ we have explored. This indicates that the spinless fermions in the 1BZ edge enhance the superconductivity. We confirm this expectation in Fig.~\ref{fig:lammu}(a), where we plot the dimensionless coupling $\lambda$ as a function of chemical potential. The Lifshitz transition between FSs of the type in Fig.~\ref{fig:FS}(a) and Fig.~\ref{fig:FS}(b) occurs at the van Hove singularity signaled by the peak in the DOS. We see that the peak in $\lambda$ as a function of $\mu$ occurs even a bit beyond the peak in the DOS, into the region with FSs that include the spinless fermions on the edge. Also, the reduction of $\lambda$ away from the peak in the DOS is much weaker in the region with FSs crossing the edge of the 1BZ, than in the region where the full FS fits within the 1BZ. Thus, we argue that the spinless fermions at the intersection between the FS and the 1BZ enhance the superconducting $T_c$ compared to the case where the full FS is within the 1BZ. This means that to increase the $T_c$ of a superconducting AAM, it is sufficient to tune the chemical potential into a region with FSs crossing the edge of the 1BZ, one does not need to exactly hit the van Hove singularity in the DOS.

The BCS prediction of $T_c$ is shown in Fig.~\ref{fig:lammu}(b). We again emphasize that this is exponentially dependent on our choice of material parameters, so relative values are more significant than absolute values. Our calculations indicate that FSs of the type in Fig.~\ref{fig:FS}(b) are optimal for $T_c$ in AAMs, and there is great potential for high $T_c$ due to the strong EMC. In fact, many theory papers set $J_{sd} = t$ \cite{Petermann2025Dec, Petermann2026Sep, Hellenes2023pwavev2, Brekke2024pwave}, in which case we would get a strong coupling $\lambda$ far outside the confines of weak-coupling BCS theory, valid for $\lambda \ll 1$. Typically, $\lambda = 0.5$ is a limit where corrections from Eliashberg theory become significant \cite{Chubukov2020Eliashberg}. It would be interesting to explore the strong coupling version of our model with larger $J_{sd}/t$ using Eliashberg theory, thus incorporating the effect of the strong EMC on the normal state renormalization \cite{Maeland2021Sep, Leraand2026Mar, Maeland2024Feb}. Unlike the case for AMs, single-magnon processes are sufficient to mediate superconductivity here, so we do not expect a dramatic reduction of $T_c$ \cite{Maeland2024Feb}.

Figure \ref{fig:lammu}(c) shows $\lambda$ as a function of $\mu$ in the region where there is a single nondegenerate FS around $\boldsymbol{X}$ as in Fig.~\ref{fig:FS}(c). Here, $\lambda$ is smaller than in the case with two FSs, even though the DOS is comparable. This indicates that the presence of two FSs enhances the superconductivity. The reason is that the magnon-mediated electron-electron interaction here is mostly repulsive when $\boldsymbol{k}$ and $\boldsymbol{k}'$ are close. Thus, larger and more FSs lead to more scattering channels that can act attractively, or at least, enhance nontrivial gap solutions with nodes. Similarly, the prediction of $T_c$ in Fig.~\ref{fig:lammu}(d) is much smaller than in Fig.~\ref{fig:lammu}(b).

Often, enhancement of magnon-mediated superconductivity relies on the low energy magnons because $g_{\boldsymbol{k},\boldsymbol{k}'}^{(1)mnn'}$ and $g_{\boldsymbol{k},\boldsymbol{k}'}^{(2)mnn'}$ do not go to zero when $\boldsymbol{k}=\boldsymbol{k}'$, and then dividing by a small magnon energy $\omega_{\boldsymbol{k}-\boldsymbol{k}',n}$ leads to a large electron-electron attraction $V_{\boldsymbol{kk}'}^{n n'}$ \cite{EirikAFMNM, ThingstadEliashberg, SunMaeland2023Aug, SunMaeland2024Mar, Brekke2023Aug, Maeland2024Feb}. Then, a large reduction in $T_c$ is revealed by the Allen-Dynes formula \cite{Allen1975Aug}, simply by replacing $\omega_c$ by the logarithmic average of the magnon spectrum. The logarithmic average of the magnon spectrum takes into account which magnons dominate the pairing \cite{Maeland2024Feb, ThingstadEliashberg}. In our case, the interaction is repulsive when $\boldsymbol{k}=\boldsymbol{k}'$. Thus , we do not believe low energy magnons at $\boldsymbol{q}=0$ are dominating the formation of superconductivity, and thus the logarithmic average of the magnon spectrum should not be much smaller than $\omega_c$. To test the importance of the lowest energy magnons, we consider $\lambda$ and $T_c$ for two magnon spectra in Fig.~\ref{fig:lammu}. The two magnon spectra are shown in Fig.~\ref{fig:wmagnon} and are mainly separated by a difference in the magnon gap. The orange magnon spectrum in Fig.~\ref{fig:wmagnon} has also in general slightly larger magnon energy. In Fig.~\ref{fig:lammu}(b), we find that the reduction of $T_c$ by increasing the magnon gap is far weaker than one would expect if the low energy magnons at $\boldsymbol{q}=0$ were dominating the attraction \cite{EirikAFMNM, Maeland2024Feb}.

We have also explored the choices of parameters in the magnon description further. We always get the same gap symmetry and the same behavior with greatest $T_c$ in the region of chemical potential with FSs of the type in Fig.~\ref{fig:FS}(b). The effects of tuning the magnon spectrum are quantitative. As we would expect, $T_c$ increases by reducing the magnon energies throughout the 1BZ, and vice versa.

In Figs.~\ref{fig:DTwD} and \ref{fig:D3BZ}, we focus on the gap on the FS of the type in Fig.~\ref{fig:FS}(b). The FS cases in Fig.~\ref{fig:FS}(a) and \ref{fig:FS}(c) show the same gap symmetry projected onto these FSs, as we show below. The same applies to the sewing matrix and qualitatively to the electron-electron interactions. The strength of the electron-electron interaction is naturally dependent on $\mu$ and the shape of the FS.

\section{Singlet-triplet mixing} \label{sec:singlettriplet}

From the electron diagonalization we have $d_{\boldsymbol{k}n}^\dagger = \sum_{r\sigma} v_{\boldsymbol{k}nr\sigma} c_{\boldsymbol{k}r\sigma}^\dagger $. We can insert this in the term from the mean-field Hamiltonian reading
\begin{align}
    \sum_{\boldsymbol{k}n} \Delta_{\boldsymbol{k}n} d_{\boldsymbol{k}n}^\dagger d_{-\boldsymbol{k},n}^\dagger &= \sum_{\boldsymbol{k}rr'\sigma\sigma'}\sum_{n} \Delta_{\boldsymbol{k}n} v_{\boldsymbol{k}nr\sigma} v_{-\boldsymbol{k},nr'\sigma'} \nonumber\\
    &\times c_{\boldsymbol{k}r\sigma}^\dagger c_{-\boldsymbol{k},r'\sigma'}^\dagger.
\end{align}
We get original basis gaps $\Delta_{\boldsymbol{k}rr'\sigma\sigma'} = \sum_{n} \Delta_{\boldsymbol{k}n} v_{\boldsymbol{k}nr\sigma} v_{-\boldsymbol{k},n r' \sigma'}$. With four sublattices and two spins, there are 64 different gap functions filling an $8\times 8$ matrix.

To analyze the pairing we look at spin singlet gaps $\Delta_{\boldsymbol{k}\uparrow\downarrow}^s = (\Delta_{\boldsymbol{k}\uparrow\downarrow}-\Delta_{\boldsymbol{k}\downarrow\uparrow})/2$ and triplets $\Delta_{\boldsymbol{k}\uparrow\uparrow}$, $\Delta_{\boldsymbol{k}\uparrow\downarrow}^t = (\Delta_{\boldsymbol{k}\uparrow\downarrow}+\Delta_{\boldsymbol{k}\downarrow\uparrow})/2$, and $\Delta_{\boldsymbol{k}\downarrow\downarrow}$. We then consider all combinations of $rr'$ and separate even and odd components in $\boldsymbol{k}$.

\begin{table}[]
    \centering
    \caption{Gap symmetries in spin and sublattice basis. In band basis $\Tilde{\Delta}_{\boldsymbol{k}}$ is $d_{xy}$-wave and $\Delta_{\boldsymbol{k}}$ is $p_y$-wave. }
    \label{tab:gapspinbasis}
    \begin{ruledtabular}
    \begin{tabular}{c|cccc}
        $rr'$ & $\Delta_{\boldsymbol{k}\uparrow\uparrow}$ & $\Delta_{\boldsymbol{k}\downarrow\downarrow}$ & $\Delta_{\boldsymbol{k}\uparrow\downarrow}^{s}$ & $\Delta_{\boldsymbol{k}\uparrow\downarrow}^{t}$  \\
        \hline
        $00$ & $p_y +i p_y$ & $p_y-ip_y$ & $d_{xy}$ & $-p_y$ \\
        $11$ & $-p_y -i p_y$ & $-p_y+ip_y$ & $d_{xy}$ & $-p_y$ \\
        $22$ & $p_y -i p_y$ & $p_y+ip_y$ & $d_{xy}$ & $-p_y$ \\
        $33$ & $-p_y +i p_y$ & $-p_y-ip_y$ & $d_{xy}$ & $-p_y$ \\
        \hline
        $01$ & $d_{xy} +i d_{xy}$ & $-d_{xy}+id_{xy}$ & $d_{xy}$ & $-p_y$ \\
        $23$ & $d_{xy} -i d_{xy}$ & $-d_{xy}-id_{xy}$ & $d_{xy}$ & $-p_y$ \\
        \hline
        $02$ & $p_y +i d_{xy}$ & $p_y+id_{xy}$ & $d_{xy}-ip_y$ & $-p_y-id_{xy}$ \\
        $13$ & $-p_y -i d_{xy}$ & $-p_y-id_{xy}$ & $d_{xy}-ip_y$ & $-p_y-id_{xy}$ \\
        \hline
        $03$ & $d_{xy} +i p_{y}$ & $-d_{xy}-ip_y$ & $d_{xy}+ip_y$ & $-p_y+id_{xy}$ \\
        $12$ & $-d_{xy} -i p_{y}$ & $d_{xy}+ip_y$ & $d_{xy}+ip_y$ & $-p_y+id_{xy}$
    \end{tabular}
    \end{ruledtabular}
\end{table}

Table \ref{tab:gapspinbasis} gives the gaps in the spin and sublattice basis. We find $p_y$ waves and $d_{xy}$ waves. When $r\neq r'$ we get nonzero even-parity triplets and odd-parity singlets along with the usual odd-parity triplets and even-parity singlets. The gap is overall odd when exchanging the two electrons in the Cooper pair, and we consider only even-frequency pairing \cite{Linder2019Oddw}. The even-parity triplets and odd-parity singlets are odd in the sublattice indices while the odd-parity triplets and even-parity singlets are even in sublattice indices. That is why we only show $rr' = 01$ and not $rr' = 10$ and so on. We have confirmed that the spin space gaps obey TRS, as expected from the result in the band basis \cite{Sigrist, Scheurer2016NCSTSC}.

Generally, the $\Delta_{\boldsymbol{k}\uparrow\uparrow}$ and $\Delta_{\boldsymbol{k}\downarrow\downarrow}$ gaps have largest amplitude with momentum close to the edge of the 1BZ. There, the spin expectation value on the FS goes to zero, and then states at opposite momenta have most equal spin contributions. The singlet $\Delta_{\boldsymbol{k}\uparrow\downarrow}^{s}$  and the triplet $\Delta_{\boldsymbol{k}\uparrow\downarrow}^{t}$ have larger amplitudes away from the 1BZ edge where electrons at opposite momenta tend to have opposite spin. Thus, there is a momentum-dependent singlet-triplet mixing of superconductivity.

\section{Topological nodes and Majorana flat bands on edges} \label{sec:edge}

Since superconductors have particle-hole symmetry, zero energy excitations at the nodes in the gap are their own antiparticles \cite{Bernevig2013}. Thus the gap nodes are Majorana cones localized in momentum space \cite{Changdar2025iwave}. We here explore the topology of the nodes. We have a noncentrosymmetric, TRS superconductor. Together with particle-hole symmetry, TRS ensures a chiral symmetry. It is then possible to find a transformation that makes the Bogoliubov-de Gennes (BdG) Hamiltonian block off-diagonal. The winding number of the nodes in the superconducting gap is defined by this off-diagonal matrix \cite{Schnyder2011NTSC, Schnyder2012NTSC, Matsuura2013NTSC, Huang2018NTSC, Changdar2025iwave}. Since $\Delta_{\boldsymbol{k}}$ is gauge dependent, the topological properties must be determined by $\Tilde{\Delta}_{\boldsymbol{k}}$ \cite{Scheurer2016NCSTSC}. In our case, we can separate the two bands into two independent sectors, and consider $2\times 2$ BdG Hamiltonians $H_{\text{BdG},n} = \sum_{\boldsymbol{k}} \boldsymbol{d}_{\boldsymbol{k}n}^\dagger H_{\text{BdG},n}(\boldsymbol{k}) \boldsymbol{d}_{\boldsymbol{k}n}$, with Nambu spinor $\boldsymbol{d}_{\boldsymbol{k}n}^\dagger = (d_{\boldsymbol{k}n}^\dagger, e^{-i\phi_{\boldsymbol{k}n}}d_{-\boldsymbol{k},n})$ and
\begin{equation}
    H_{\text{BdG},n}(\boldsymbol{k}) = \epsilon_{\boldsymbol{k}n} \tau_z + \Tilde{\Delta}_{\boldsymbol{k}n}\tau_y = \begin{pmatrix}
        \epsilon_{\boldsymbol{k}n} & -i\tilde{\Delta}_{\boldsymbol{k}n} \\
         i\tilde{\Delta}_{\boldsymbol{k}n} & -\epsilon_{\boldsymbol{k}n}
    \end{pmatrix}.
\end{equation}
Here, $\tilde{\Delta}_{\boldsymbol{k}n}$ is the real, even-parity gap and we reinstate the band index. The use of Pauli matrix $\tau_y$ is a convenient choice, and it corresponds to multiplying the gap globally by $-i$ which we are always free to do. When we sort the bands by energy, they are even in momentum due to the effective time-reversal symmetry, so we used $\epsilon_{-\boldsymbol{k},n} = \epsilon_{\boldsymbol{k}n}$.

Chiral symmetry means we can always transform to a basis where 
\begin{equation}
    U^\dagger H_{\text{BdG},n}(\boldsymbol{k}) U =  \begin{pmatrix}
        0 & q_n(\boldsymbol{k}) \\
        q_n^*(\boldsymbol{k}) & 0
    \end{pmatrix}.
\end{equation}
If we have a node at $\boldsymbol{k}_0$ for band $n$, the winding number of the node is the winding of $q_n(\boldsymbol{k})$ calculated on a circle encompassing $\boldsymbol{k}_0$, i.e., $\boldsymbol{k}_0 + r(\cos\theta,\sin\theta)$. The winding is \cite{Schnyder2012NTSC}
\begin{equation}
\nu_n=\frac{1}{2\pi}\oint_C d\boldsymbol{k}\cdot\nabla_{\boldsymbol{k}}
\arg q_n(\boldsymbol{k}) = \frac{1}{2\pi}\int_0^{2\pi} d\theta \partial_\theta \arg q_n(\theta).
\end{equation}
We can choose $U^\dagger = \frac{1}{\sqrt{2}}\begin{pmatrix}
    1 & 1 \\ 1 & -1
\end{pmatrix}$ to get $q_n(\boldsymbol{k}) = \epsilon_{\boldsymbol{k}n}+i\Tilde{\Delta}_{\boldsymbol{k}n}$. 
The intuitive picture of the winding number is to imagine $\epsilon_{\boldsymbol{k}n}+i\Tilde{\Delta}_{\boldsymbol{k}n}$ as a complex number that moves as we traverse the circle. We then ask if it winds around 0 in the complex plane. Counterclockwise winding of $q_n(\boldsymbol{k})$ means positive winding number. However, note that we could choose a different $U^\dagger$ and get $q_n(\boldsymbol{k}) = \epsilon_{\boldsymbol{k}n}-i\tilde{\Delta}_{\boldsymbol{k}n}$, so the sign of the winding is not unique. Relative signs between nodes is meaningful, as long as we fix $q_n(\boldsymbol{k}) = \epsilon_{\boldsymbol{k}n}+i\tilde{\Delta}_{\boldsymbol{k}n}$. 

To compute the winding number we need to extend the gap to the full EBZ and imagine a lower temperature where the gap is nonzero with amplitude $\Delta_d$.
Furthermore, we assume the gap has the same symmetry at lower temperature as the one found in the linearized gap equation. The preservation of gap symmetry with temperature is highly likely, since we do not find any competing gap symmetry that is close to being preferred over the one we present. 
We solve the FS averaged gap equation and then find the gap as a function of momentum only parallel to the FS. The BCS box potential suggests that the gap is nonzero only in a small region around the FS given by the maximum magnon energy. Extending the gap to be nonzero in the entire 1BZ does not change the topology since in the regions farther from the FS, the normal state dispersion is already gapped. We argue below that $\Tilde{\Delta}_{\boldsymbol{k}n} = \Delta_d \sin(\sqrt{2}k_x)\sin(\sqrt{2}k_y)$ is a natural extension to the EBZ.

\begin{figure*}
    \centering
    \includegraphics[width=0.9\linewidth]{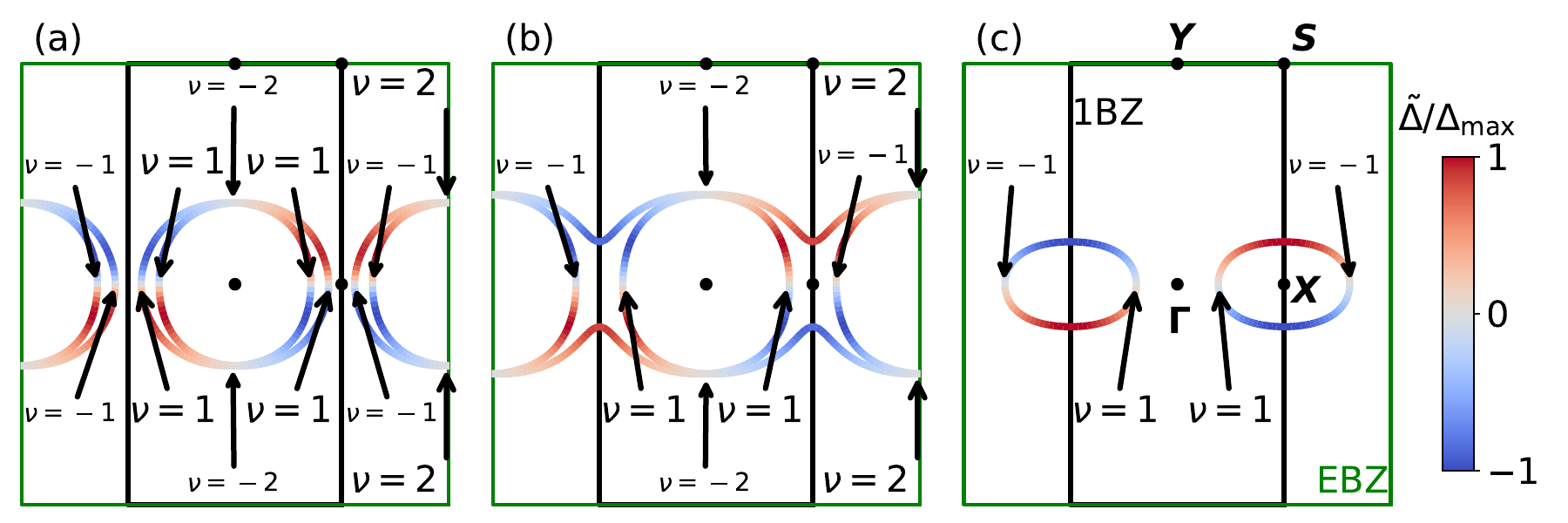}
    \caption{$\Tilde{\Delta}_{\boldsymbol{k}}$ for three different choices of chemical potential with winding number $\nu$ of nodes shown by arrows. (a) $\mu = -3.9t$, (b) $\mu = -3.7t$, and (c) $\mu = 3.7t$. We plot the gap in the EBZ and also mark the 1BZ in black. For (b) and (c), the FSs cross the edge of the 1BZ. We then see that the sum of winding numbers is nonzero within the 1BZ, while it is zero in the EBZ, due to the antiperiodicity of $\Tilde{\Delta}_{\boldsymbol{k}}$. The parameters are the same as Fig.~\ref{fig:DTwD}.}
    \label{fig:DTnu}
\end{figure*}

In Fig.~\ref{fig:DTnu}, we show the gap $\Tilde{\Delta}_{\boldsymbol{k}n}$ in the three kinds of FSs we consider, and mark the winding number $\nu = \sum_n \nu_n$ at each node. The nodes on the line $k_y = 0$ are doubly degenerate. In these cases, we show the sum over bands, where each band has the same winding. This confirms that all the nodes are topologically nontrivial. The sum of winding numbers over the 1BZ is nonzero, while the general expectation is that they sum to zero \cite{Okuma2018sum0, Le2022Julsum0}. This is resolved by the fact that the sum over winding numbers is opposite in the neighboring Brillouin zone due to the antiperiodicity of $\Tilde{\Delta}_{\boldsymbol{k}n}$. The argument for zero sum of winding numbers relies on folding the 1BZ into a torus. With the antiperiodicity that is not possible here. Instead it is the EBZ which can be folded into a torus, and the sum over winding numbers in the EBZ is indeed zero.

\begin{figure}
    \centering
    \includegraphics[width=\linewidth]{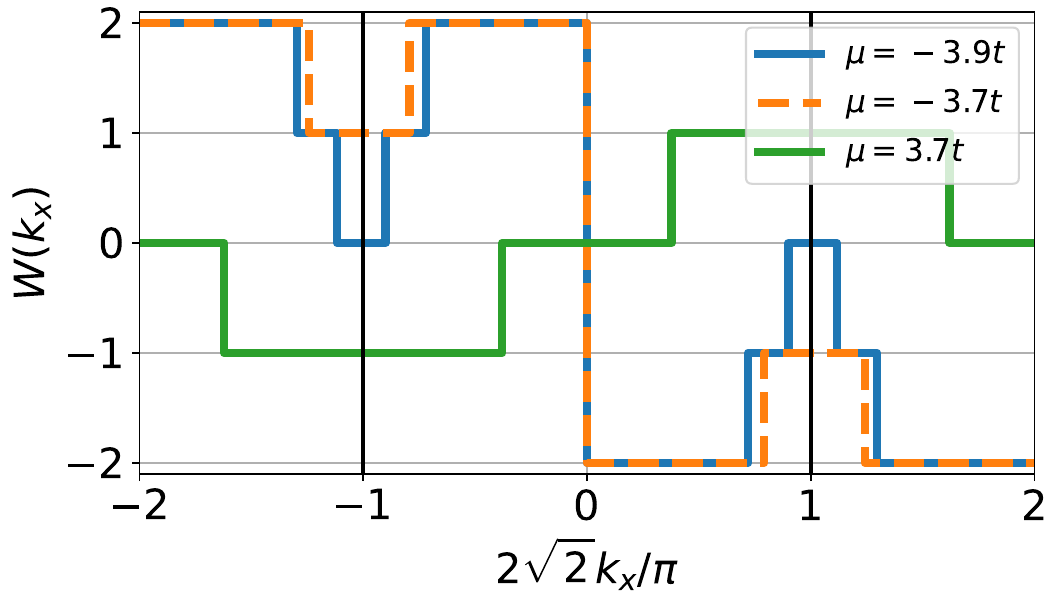}
    \caption{The 1D winding number $W(k_x)$ for three choices of chemical potential corresponding to Fig.~\ref{fig:FS}. Vertical black lines show the 1BZ and we find that $W(k_x)$, just like $\Tilde{\Delta}_{\boldsymbol{k}}$, is antiperiodic. Periodicity is found by extending the $k_x$ axis to the EBZ.}
    \label{fig:Wkx}
\end{figure}

The nonzero winding numbers indicate the presence of Majorana flat bands in a ribbon geometry. We consider a ribbon with open boundary conditions in the $y$ direction and periodic boundary conditions in the $x$ direction. 
The winding numbers of the nodes only tell us the change in the number of edge states. To predict the number of Majorana flat bands in a ribbon geometry at $k_x$, we define
the 1D winding number over $k_y$ at fixed $k_x$ \cite{Sato2011topoflat}
\begin{equation}
    W_n(k_x) = \frac{1}{2\pi}\int_{-\pi/\sqrt{2}}^{\pi/\sqrt{2}} dk_y \partial_{k_y} \arg q_n(k_x, k_y).
\end{equation}
Figure \ref{fig:Wkx} shows $W(k_x) = \sum_n W_n(k_x)$ at three values of chemical potential corresponding to three different FSs. Like $\Tilde{\Delta}_{\boldsymbol{k}}$, $W(k_x)$ is antiperiodic. Still, since the sign of the winding is not uniquely defined, only the absolute value of $W(k_x)$ matters. The number of Majorana flat bands at $k_x$ is $|W(k_x)|$. Hence, periodicity within the 1BZ is regained, as we should expect for the energy spectrum.

In the ribbon calculation, we go back to real space, and do a partial FT
\begin{equation}
    c_{i,r,\sigma} = c_{x_i,y_i,r,\sigma} = \frac{1}{\sqrt{N_x}}\sum_{k_x} c_{k_x,y_i,r,\sigma}e^{ik_x x_i}.
\end{equation}
There are $N_x$ sites in $x$-direction and $N_y$ sites in the $y$ direction. Due to periodic boundary conditions, $x_{N_x} = x_0$, while only $y_0, \dots y_{N_y-1}$ exist due to open boundary conditions. 

The gap in the spin basis is complicated, but we can capture the correct sign structure of the band basis gap by only keeping a subset of the spin basis gaps. Specifically we consider $\Delta_{01,\uparrow\downarrow}^s$, the intersublattice spin-singlet gap that is $d_{xy}$-wave along with its companions with sublattice indices $rr' = 10, 23, 32$. 
These spin-singlet gaps are also antiperiodic in the 1BZ.
This comes about because the pairing happens on different sublattices. Actually, only intrasublattice pairing is guaranteed to give gaps that are periodic with the 1BZ. 

The real space pairing can be described by TNN pairing as follows
\begin{align}
    \sum_{i\sigma r \boldsymbol{\nu}} (\sigma \Delta_{\boldsymbol{\nu}} c_{x_i,y_i,r,\sigma}^\dagger c_{x_i+\nu_x,y_i+\nu_y,\bar{r},-\sigma}^\dagger + \text{H.c.}).
\end{align}
Here, $\bar{r}$ is the sublattice with opposite classical spin direction as sublattice $r$, $\Delta_{\boldsymbol{\nu}} = -\Delta_d/4$ if the TNN vector is $\boldsymbol{\nu} = \pm (\sqrt{2},\sqrt{2})$, and $\Delta_{\boldsymbol{\nu}} = \Delta_d/4$ if the TNN vector is $\boldsymbol{\nu} = \pm (\sqrt{2},-\sqrt{2})$. 
A full 2D FT gives
\begin{equation}
    \sum_{\boldsymbol{k}r\sigma} (\Delta_d \sin(\sqrt{2}k_x)\sin(\sqrt{2}k_y) \sigma c_{\boldsymbol{k},r,\sigma}^\dagger c_{-\boldsymbol{k},\bar{r},-\sigma}^\dagger + \text{H.c.}),
\end{equation}
so this indeed gives a spin-singlet intersublattice $d_{xy}$-wave gap $\Delta_{r\bar{r}\uparrow\downarrow}^s(\boldsymbol{k}) = \Delta_d \sin(\sqrt{2}k_x)\sin(\sqrt{2}k_y)$. We see that it is antiperiodic under the 1BZ, $\Delta_{r\bar{r}\uparrow\downarrow}^s(\boldsymbol{k}+\boldsymbol{G}_x) = -\Delta_{r\bar{r}\uparrow\downarrow}^s(\boldsymbol{k})$ with $\boldsymbol{G}_x = (\pi/\sqrt{2},0)$, just as the gap $\Tilde{\Delta}_{\boldsymbol{k}}$ in the band basis with time-reversed gauge. 
Thus, intersublattice pairing between TNN sites explains the antiperiodicity of the gap function in the band basis. 
Furthermore, if we take this as the only gap in the spin basis and transform into the band basis we get that $\Delta_{\boldsymbol{k}}$ is $p_{y}$-wave just as in the full solution of the gap equation in the odd-parity gauge. Hence, the chosen singlet paring is representative, even though it does not contain the full singlet-triplet mixing of Table~\ref{tab:gapspinbasis}. 

\begin{figure*}
    \centering
    \includegraphics[width=0.9\linewidth]{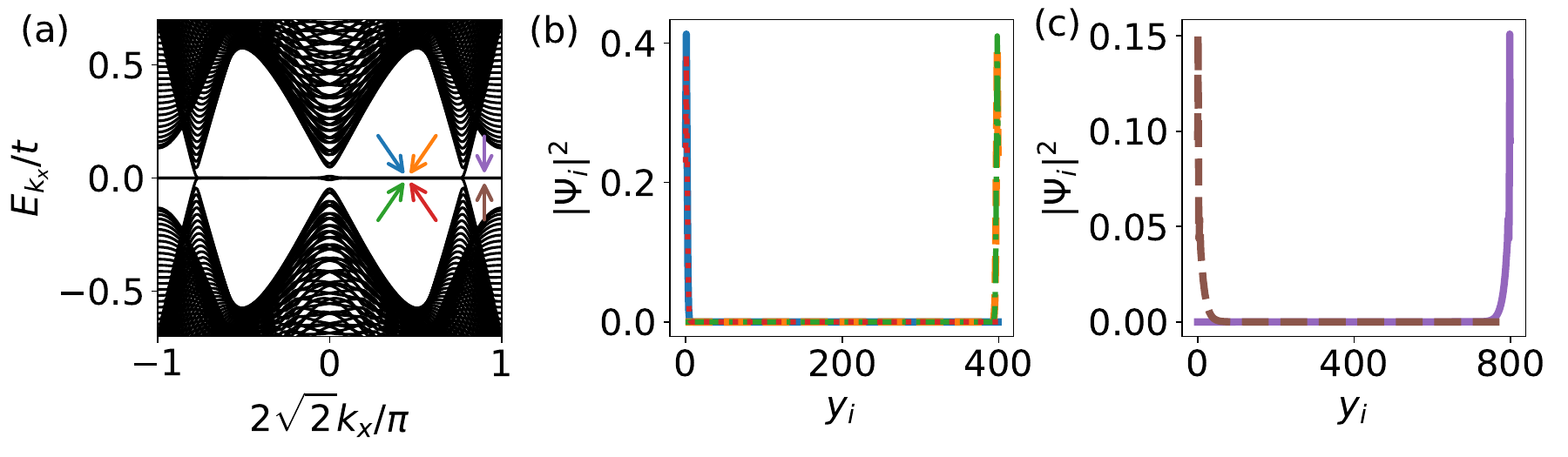}
    \caption{(a) Ribbon geometry spectrum for $\Delta_d = t$ and $N_y = 200$. There are two or four zero energy modes for all $k_x$. (b) The four zero energy states at $k_x = 0.5$. Colors correspond to the arrows in (a). Here, we use $\Delta_d = 2t$ and $N_y = 400$ to eliminate finite-size effects. (c) The two zero energy modes at $k_x = 1.0$ for $\Delta_d = 2t$ and $N_y = 800$. The remaining parameters are the same as Fig.~\ref{fig:ek}.}
    \label{fig:ribbon}
\end{figure*}

The ribbon BdG Hamiltonian is
\begin{equation}
    H_{\text{BdG}} = \sum_{k_x} \boldsymbol{c}_{k_x}^\dagger H_{k_x} \boldsymbol{c}_{k_x},
\end{equation}
with
\begin{align}
    \boldsymbol{c}_{k_x}^\dagger &= (c_{k_x,y_0,0,\uparrow}^\dagger, c_{k_x,y_0,0,\downarrow}^\dagger, c_{k_x,y_0,1,\uparrow}^\dagger, c_{k_x,y_0,1,\downarrow}^\dagger, \nonumber\\
    &c_{k_x,y_1,2,\uparrow}^\dagger, \dots c_{k_x,y_{N_y-1},3,\downarrow}^\dagger, \nonumber \\
    &c_{-k_x,y_0,0,\uparrow}, \dots c_{-k_x,y_{N_y-1},3,\downarrow}).
\end{align}
We do not show the explicit form of the $8N_y \times 8N_y$ matrix $H_{k_x}$. For completeness, Appendix \ref{app:PFT} shows the partial FT of the terms in the electron Hamiltonian $H_e$ in Eq.~\eqref{eq:He} and of the real space spin-singlet pairing. It is then clear how to construct $H_{k_x}$.
The eigenvalues of $H_{k_x}$ give us the bands in the ribbon geometry where we expect zero energy surface states. To identify surface states, we consider the weight of the eigenstates on different $y_i$. To achieve this, we define $|\Psi(y_i)|^2$ as the sum of squares of the eigenvector elements related to row $y_i$, namely, four elements in the electron sector, and four in the hole sector. 
We consider an unrealistically large $\Delta_d/t$ to limit finite size effects. The topology is not affected by the gap amplitude.

We confirm the number of edge states and presence of Majorana flat bands by computing the ribbon spectrum in Fig.~\ref{fig:ribbon}. We find four zero energy modes in momentum ranges where we expect two Majorana flat bands, and two zero energy modes in momentum ranges where we expect one Majorana flat band. 
In a ribbon geometry, two zero energy modes at opposite edges corresponds to a single edge state in an open system with a connected boundary. Thus, the result in Fig.~\ref{fig:ribbon} matches the expectation based on $W(k_x)$ in Fig.~\ref{fig:Wkx}. The ribbon spectrum also matches the expectation from $W(k_x)$ for other choices of chemical potential. The opening of a gap around $k_x=0$ in Fig.~\ref{fig:ribbon} is a finite size effect, due to the node in the bulk spectrum giving a small gap of bulk states in the ribbon.

For the cases explored in Fig.~\ref{fig:Wkx}, we see that the FSs of the type in Figs.~\ref{fig:FS}(b) and \ref{fig:DTnu}(b) are special in that there are Majorana flat bands at all $k_x$. Typically, these edge states only exist in specific regions of momentum, sometimes in rather limited parts of the 1BZ \cite{Changdar2025iwave, Huang2018NTSC, He2018JulNTSC, Zhang2019MarNTSC, Zhang2019OctNTSC, Bazarnik2023FebNTSC}. This of course depends on the shape of the FS and the symmetry of the gap function.

\section{Conclusion} \label{sec:conclusion}
We consider a four sublattice noncolinear and coplanar magnetic ground state on a rotated square lattice. This 2D model is an AAM with $p$-wave spin splitting of electons and magnons. The ground state is inspired by CeNiAsO, but our results should be relevant to many odd-parity-wave magnets. We derive the magnon spectrum by linear spin wave theory and the electron bands from a tight-binding model. We then find the electron-magnon coupling, which should be strong as it derives from the same term which gives rise to the large nonrelativistic spin splitting of the electron bands. The magnons mediate an effective electron-electron interaction which we insert into a generalized BCS theory of superconductivity. We find that the magnons mediate intrinsic nodal topological superconductivity of $d$-wave type. There is a potential for large enhancement of the critical temperature in regions of chemical potential where the Fermi surfaces cross the boundary of the first Brillouin zone. At these intersection of the FS and the edge of the 1BZ, we find spinless fermions. This momentum dependence of the electron spin expectation value translates into a momentum dependence of the singlet-triplet mixing of superconductivity. The topological nodes lead to Majorana flat bands at the edges. We demonstrate these edge states by a calculation of the bands in a ribbon geometry.    

\textit{Note added.} During the final stages of our work, Ref.~\cite{Leraand2026Nov} appeared, which also studies magnon-mediated superconductivity in an AAM. They consider a different magnetic GS and the case where the electron spin splitting is comparable to the maximum magnon energy. Thus, the two works complement each other.

\section*{Acknowledgments}
We thank Johannes Mitscherling for useful discussions.
This work was supported by the Deutsche Forschungsgemeinschaft (DFG, German Research Foundation) through SFB 1170 (project ID 258499086) and the W{\"u}rzburg-Dresden Cluster of Excellence ctd.qmat (EXC 2147, project ID 390858490).

\appendix

\section{Calculating the sewing matrix} \label{app:sewing}
In our case we have the non-symmorphic TRS $T\boldsymbol{\tau}$ so we must also account for the sublattice changes when applying the time-reversal operator. We must flip spin, but also exchange sublattices $0\leftrightarrow 1$ and $2\leftrightarrow 3$. The effective time-reversal operator is $T\boldsymbol{\tau} = \Theta P_m$, where $\Theta = i (I_2\otimes \tau_x) \otimes \sigma_y K$, $K$ denotes complex conjugation, and $P_m$ inverts momentum. To be clear, the action on an eigenvector is
\begin{equation}
    \Theta  \boldsymbol{v} = \Theta \begin{pmatrix}
        v_{0\uparrow}\\
        v_{0\downarrow} \\
        v_{1\uparrow}\\
        v_{1\downarrow} \\
        v_{2\uparrow}\\
        v_{2\downarrow} \\
        v_{3\uparrow}\\
        v_{3\downarrow}
    \end{pmatrix} = \begin{pmatrix}
        v_{1\downarrow}^* \\
        -v_{1\uparrow}^* \\
        v_{0\downarrow}^*  \\
        -v_{0\uparrow}^* \\
        v_{3\downarrow}^* \\
        -v_{3\uparrow}^* \\
        v_{2\downarrow}^* \\
        -v_{2\uparrow}^*
    \end{pmatrix},
\end{equation}
where we suppress the band and momentum indices, which are unaffected by $\Theta$.

We obtain the eigenvectors numerically. Upon asserting our gauge choice that the first element in each eigenvector is real and positive, we name the eigenvectors $\boldsymbol{v}_{\boldsymbol{k}}^{\text{num}}$. Here, we suppress the band index.
The difference between $\boldsymbol{v}_{-\boldsymbol{k}}^{\text{TR}} = \Theta \boldsymbol{v}_{\boldsymbol{k}}^{\text{num}}$ and $\boldsymbol{v}_{-\boldsymbol{k}}^{\text{num}}$ should be precisely the sewing matrix $e^{i\phi_{\boldsymbol{k}}}$. From Ref.~\cite{Scheurer2016NCSTSC}, $v_{\boldsymbol{k}} = e^{-i\phi_{\boldsymbol{k}}} \Theta v_{-\boldsymbol{k}}$. We rewrite to $ \boldsymbol{v}_{-\boldsymbol{k}}^{\text{num}} = -e^{-i\phi_{\boldsymbol{k}}}  \Theta \boldsymbol{v}_{\boldsymbol{k}}= -e^{-i\phi_{\boldsymbol{k}}} \boldsymbol{v}_{-\boldsymbol{k}}^{\text{TR}}$. Using that the eigenvectors are normalized, we get $e^{i\phi_{\boldsymbol{k}}} = - \boldsymbol{v}_{-\boldsymbol{k}}^{\text{num}\dagger}  \boldsymbol{v}_{-\boldsymbol{k}}^{\text{TR}}$. 
Alternatively, writing $e^{i\phi_{\boldsymbol{k}}} = - \boldsymbol{v}_{-\boldsymbol{k}}^{\text{num}\dagger}\Theta \boldsymbol{v}_{\boldsymbol{k}}^{\text{num}}$ shows that this is the diagonal of the sewing matrix \cite{Fang2012sewing, Gawedzki2017sewing, Ahn2019sewing}.

\section{Partial Fourier transform} \label{app:PFT}

The partial FT for the chemical potential term gives
\begin{align}
    -\mu \sum_{i\sigma} c_{i\sigma}^\dagger c_{i\sigma} &=  -\mu \sum_{r,x_i\in r,y_i\in r, \sigma} c_{x_i,y_i,r,\sigma}^\dagger c_{x_i,y_i,r,\sigma} \nonumber\\
    &=-\mu \sum_{k_x,r,y_i\in r,\sigma} c_{k_x,y_i,r,\sigma}^\dagger c_{k_x,y_i,r,\sigma}.
\end{align}
For the sd-coupling term we get
\begin{align}
    H_{sd} &= -J_{sd}S \sum_{r\sigma\sigma', x_i,y_i\in r, } \boldsymbol{m}_r \cdot c_{x_i,y_i,r,\sigma}^\dagger \boldsymbol{\sigma}_{\sigma\sigma'} c_{x_i,y_i,r,\sigma'} \nonumber\\
    &= -J_{sd}S \sum_{k_x r\sigma y_i \in r} [(m_{rx}-i\sigma m_{ry})c_{k_x,y_i,r,\sigma}^\dagger c_{k_x,y_i,r,-\sigma} \nonumber \\
    &+ \sigma m_{rz} c_{k_x,y_i,r,\sigma}^\dagger c_{k_x,y_i,r,\sigma}].
\end{align}

NN hopping to sublattice 0 yields
\begin{align}
    &\sum_{x_i,y_i\in 0, \sigma} [c_{x_i,y_i,0,\sigma}^\dagger c_{x_i+1/\sqrt{2},y_i+1/\sqrt{2},2,\sigma} \nonumber\\
    &+ c_{x_i,y_i,0,\sigma}^\dagger c_{x_i+1/\sqrt{2},y_i-1/\sqrt{2},2,\sigma} \nonumber\\
    &+ c_{x_i,y_i,0,\sigma}^\dagger c_{x_i-1/\sqrt{2},y_i+1/\sqrt{2},3,\sigma} \nonumber\\
    &+ c_{x_i,y_i,0,\sigma}^\dagger c_{x_i-1/\sqrt{2},y_i-1/\sqrt{2},3,\sigma}] \nonumber\\
    &= \sum_{k_x, y_i\in 0, \sigma} [e^{ik_x/\sqrt{2}}(c_{k_x,y_i,0,\sigma}^\dagger c_{k_x,y_{i+1},2,\sigma} \nonumber\\
    &+ c_{k_x,y_i,0,\sigma}^\dagger c_{k_x,y_{i-1},2,\sigma}) + e^{-ik_x/\sqrt{2}}(c_{k_x,y_i,0,\sigma}^\dagger c_{k_x,y_{i+1},3,\sigma} \nonumber\\
    &+ c_{k_x,y_i,0,\sigma}^\dagger c_{k_x,y_{i-1},3,\sigma})].
\end{align}
The same pattern repeats for hopping to sublattice 1 from sublattices 3 and 2, hopping to 2 from 1 and 0, and hopping to 3 from 0 and 1.

NNN hopping to sublattice 0 yields
\begin{align}
    &\sum_{k_x, y_i\in 0, \sigma} [c_{k_x,y_i,0,\sigma}^\dagger c_{k_x,y_{i+2},0,\sigma} + c_{k_x,y_i,0,\sigma}^\dagger c_{k_x,y_{i-2},0,\sigma}) \nonumber\\
    &+ 2\cos(\sqrt{2}k_x)c_{k_x,y_i,0,\sigma}^\dagger c_{k_x,y_{i},1,\sigma} ].
\end{align}
The same is seen for hopping to sublattice 1 from sublattices 1 and 0, hopping to sublattice 2 from 2 and 3, and hopping to sublattice 3 from 3 and 2.

TNN hopping to  sublattice 0 yields
\begin{align}
    &\sum_{k_x, y_i\in 0, \sigma} [2\cos(\sqrt{2}k_x)(c_{k_x,y_i,0,\sigma}^\dagger c_{k_x,y_{i+2},1,\sigma} \nonumber\\
    &+ c_{k_x,y_i,0,\sigma}^\dagger c_{k_x,y_{i-2},1,\sigma}) ].
\end{align}
We get the same for hopping to sublattice 1 from 0, to 2 from 3, and to 3 from 2.

The partial FT of the real space singlet pairing is
\begin{align}
    &\frac{\Delta_d}{2} \sum_{k_x,r,y_i\in r, \sigma} \Big(\sigma [-i\sin(\sqrt{2}k_x) c_{k_x,y_i,r,\sigma}^\dagger c_{-k_x,y_{i+2},\bar{r},-\sigma}^\dagger \nonumber\\
    &+ i\sin(\sqrt{2}k_x) c_{k_x,y_i,r,\sigma}^\dagger c_{-k_x,y_{i-2},\bar{r},-\sigma}^\dagger] + \text{H.c.}\Big).
\end{align}

\bibliography{main.bbl}

\end{document}